%% file: main.tex
\documentclass[aps,prab,reprint,floatfix,superscriptaddress]{revtex4-2}
\usepackage{graphicx}
\usepackage{amsmath,amssymb,bm}
\usepackage{url}
\usepackage{tikz}

\usepackage{cmap}
\definecolor{c111111}{HTML}{111111}
\definecolor{c1f3b5c}{HTML}{1F3B5C}
\definecolor{c2c5f8a}{HTML}{2C5F8A}
\definecolor{c4a6fa5}{HTML}{4A6FA5}
\definecolor{c555555}{HTML}{555555}
\definecolor{c666666}{HTML}{666666}
\definecolor{c7fa8d0}{HTML}{7FA8D0}
\definecolor{c9aa0a6}{HTML}{9AA0A6}
\definecolor{c9c9c9c}{HTML}{9C9C9C}
\definecolor{cb9b9b9}{HTML}{B9B9B9}
\definecolor{cbbbbbb}{HTML}{BBBBBB}
\definecolor{cc0392b}{HTML}{C0392B}
\definecolor{cf3f6fa}{HTML}{F3F6FA}
\definecolor{cffffff}{HTML}{FFFFFF}
\begin{document}
\title{Separating model error from measurement error in storage-ring diagnostics before the machine is built}
\author{Jiaju Hu}
\affiliation{National Synchrotron Radiation Laboratory, University of Science and Technology of China, Hefei 230029, China}
\author{Qian Wang}
\affiliation{National Synchrotron Radiation Laboratory, University of Science and Technology of China, Hefei 230029, China}
\author{Tao Liu}
\affiliation{School of Nuclear Science and Technology, University of Science and Technology of China, Hefei 230026, China}
\author{Wenshu Liang}
\affiliation{National Synchrotron Radiation Laboratory, University of Science and Technology of China, Hefei 230029, China}
\author{Qi Chen}
\affiliation{School of Nuclear Science and Technology, University of Science and Technology of China, Hefei 230026, China}
\author{Qing Luo}
\email{luoqing@ustc.edu.cn}
\affiliation{National Synchrotron Radiation Laboratory, University of Science and Technology of China, Hefei 230029, China}
\affiliation{School of Nuclear Science and Technology, University of Science and Technology of China, Hefei 230026, China}
\begin{abstract}
A next-generation electron storage ring runs at high current, small bunch size and strong nonlinearity, so intrabeam scattering and impedance couple strongly to the nonlinear dynamics, and a collider must add the beam-beam interaction. Therefore, on the design side, separately optimized workflows may converge to a jointly infeasible solution; on the measurement side, a converged fit can absorb physics the model does not contain, leaving a residual commensurate with that of a correct model, so it is neither caught by the residual nor removed by more or more accurate data. We claim that, for a given channel set, whether a fit can be fooled this way is decidable before construction. Writing the loop as $\mathcal{G}=\mathcal{M}\circ\mathcal{S}\circ\mathcal{D}$, we prove three results under stated conditions. First, the rank of a measurement set is fixed by the multipole content of its field patterns, its margin by the smallest projected singular value. Second, parametric and structural error are separable only if the residual retains a component outside the parameter span; otherwise the loop settles into false closure, testable as a chi-squared statistic, and on a controlled model an injected coupling error that moves the size readings by 20 standard deviations leaves the sizes-only test at 6.5\% power, while two 2xy pickups raise it to 24.5\% and reduce the error bar on the coupling by a factor of five. Third, identifiability and convergence are governed by one scalar, the Friedrichs angle. The three answers make a diagnostic design method completable before construction, and the same accounting fixes the sensor budget of a digital twin and the precondition of a phase-space reconstruction.
\end{abstract}
\maketitle

\section{Introduction}

Given a ring, a set of diagnostic channels and a model of what the ring should do, whether a discrepancy in the model can be told apart from a miscalibration of the instruments decides whether a commissioning effort ends with a calibrated machine or with a fit that is wrong for a reason no residual reveals. This paper turns that standard into a number. The number is computed from the design optics and the channel definition, before the machine is built, and it answers three questions: whether the channel set sees the effect at all, whether it can separate it from a miscalibration, and which kind of channel to add if it cannot. The configuration that does the reading is itself a design variable: the same quantities that say what a channel set can determine also say how to choose it.

These three questions are old in practice. While the phase space was separable it was neither necessary nor possible to put it this way; it became a question once the constraint sets of the processes overlapped. For most of the history of the electron storage ring the horizontal emittance followed from the lattice and from radiation damping, the vertical from a coupling treated as an error to be corrected, and the longitudinal from the radio-frequency system and the impedance, each optimized and then verified without reference to the other two. For the next generation of high-luminosity colliders and synchrotron radiation sources this workflow has been failing: in a crab-waist collider the beam-beam interaction couples the transverse and longitudinal degrees of freedom \cite{r1}, while in light sources near the diffraction limit round-beam operation and SSMB tighten the shared constraints \cite{r2,r3}. When process constraints overlap, independent sequential optimizations can converge to a point outside the joint feasible set: separate optima need not remain optimal under the joint constraint set. Our remedy is a closed loop: take $\mathcal{D}$ to be the design optimizer, $\mathcal{S}$ the simulator, $\mathcal{M}$ the measurement system; the loop is the composition $\mathcal{G}=\mathcal{M}\circ\mathcal{S}\circ\mathcal{D}$, closed by feeding the residual between predicted and measured channel vectors back to $\mathcal{D}$ or to $\mathcal{S}$. Three conditions decide whether such a loop closes on the physical state or on a self-consistent error: output compatibility, resolution compatibility, and attributability (Sec. II C).

The object offered here is a joint framework for diagnostics and the model, which makes beam dynamics and beam diagnostics a single problem: the parameter vector and the channel space are shared; a monitor's field pattern fixes which moment a channel returns, and the model fixes what that moment responds to. Diagnosis and model therefore cannot be fixed separately and in isolation without losing identifiability.

The framework and its three propositions answer the three questions in Sec. II D (with the criterion computed in Secs. II F and II G and proved in Appendix A), and its assumptions are examined in Sec. III. The lattice instance of Sec. IV and the diagnostic channels of Sec. V test the framework's scope; Sec. VI grades the evidence (Sec. VI A) and checks the test quantitatively on a controlled model; Sec. VII demonstrates the audit on the 885 m design lattice (Sec. VII A) and draws the consequences for digital twins and phase-space reconstruction.

Two bodies of practice are close to the work discussed here, and both work from data taken on a built machine. Orbit-response fitting determines the linear optics by fitting a measured response matrix with a model that carries gradient and gain errors \cite{r4}; model-independent analysis recovers the coupled linear optics from turn-by-turn data without assuming a model \cite{r5}; and even fast closed-orbit modulation (LOCOM), which fits thousands of modulated orbits in about a second, still encounters degeneracy and error leakage between adjacent quadrupoles \cite{r6}. This paper asks, before the machine is built, why such degeneracies persist regardless of acquisition speed, whether the channel set itself can separate structural from calibration errors, and which kind of channel to add if it cannot.

Bayesian calibrations of accelerator digital twins on real rings are already being run as inversions of orbit-response data, and a recent Booster-level study reveals sharp orbit predictions accompanied by strongly correlated inferred quadrupole deviations \cite{r7}. In parallel, generative and differentiable-simulation methods have shown that detailed four- and six-dimensional phase-space distributions can be reconstructed from compact scan datasets and validated against held-out measurements \cite{r23,r24}; maximum-entropy tomography on a hadron beam has likewise reconstructed a four-dimensional distribution from one-dimensional profiles while showing that an unmeasured hollow core can hide behind identical projections of every measured axis \cite{r25}. Our framework addresses the dual design-time problem behind these advances: it explains the geometric origin of such parameter correlations and degeneracies, quantifies which directions are anchored by the measurement operator rather than by a parameterization or prior manifold (Corollary 2.2), and guides channel selection to shrink the unmeasured null space before commissioning. Two studies address the diagnostic-design question directly: Vilsmeier et al. derive the analytic Jacobian linking the orbit response matrix to quadrupole errors and to monitor and steerer gains, read degeneracy and quasi-degeneracy from its eigenvalue spectra, and mitigate the gains by a two-stage fit with the gains frozen \cite{r8}; Li et al. scan monitor counts from one to six per period and find the quality of the monitors more important than their number, with the brightness prediction error as the yardstick \cite{r9}. The design-time audit of both questions, with the nuisance-inclusive counting bound and the quantitative trade-off between channel count and the declared error basis, is what the framework of this paper supplies.

The underlying mathematics is classical (its sources are cited in Supplemental Material S.2), and that a measurement cannot recover information it does not contain is likewise a commonplace of information theory; what this paper claims is the accelerator form of that commonplace: the missing information can be named, quantified, minimally repaired, and the decision can be made before the machine is built. Compared with existing practice, the framework writes four judgments as quantities that can be checked and completed before construction. First, what this channel set sees: it is given by the row space of the measurement operator, fixed by the multipole content of the field patterns and independent of noise and bandwidth (Proposition 1); at a target resolution $\varepsilon$ the number of attributable directions can simply be counted (Sec. II G, step 4). Second, how well it is read: rank and variance are two accounts, each with its own means of improvement, and the second kind of improvement is powerless against the first kind of problem (Proposition 1); this explains why the empirical finding that “quality matters more than quantity” holds on the variance account once full rank is secured. Third, whether a wrong fit would be discovered: it is given by the exact decision on $\mathrm{rank}(PJ_\varphi)$, together with the nominal false-alarm rate and the detectable level $\delta_{\min}$ of the $\chi^{2}$ test, and the decision is made before the machine is built (Proposition 2, Sec. VI D). Fourth, which channels to add: a constrained design problem that maximizes $\sigma_{\min}(PJ_\varphi)$ under a cost budget, in which the missing channel can be named and the price of cutting channels is read off the table (Proposition 3, Sec. VII A, Table II). Within the declared model class (local linear, finite-dimensional discrepancy basis) the four form a closed set of quantitative statements: what is structurally determinable (rank), how well it is determined (variance), what is structurally unrecoverable (the null space and false closure), and how to choose the channels (max $\sigma_{\min})$.

See Supplemental Material for the feasibility instance (S.1), the positioning against existing results (S.2), the controlled-model parameters (S.3), the controlled check of Corollary 2.2 (S.4), the evidence index (S.5), the checks behind Remarks 1 and 3 including the basis ladder on the design lattice (S.6), and the off-block magnitude of the measurement operator (S.7), which includes Refs. \cite{r39,r40,r41,r42}.

\section{Framework: coupling, decomposition, and the closed loop}

\subsection{Discussion of the phase space}

A storage ring is usually described by a list of parameters: horizontal and vertical emittances, bunch length, energy spread, tunes, chromaticities, lifetime, luminosity, momentum acceptance. Each is commonly optimized by a separate procedure that assumes the others stand still. That assumption is not idle: it underlies lattice design, impedance budgeting and most operational tuning, and it holds well over a wide range of parameters.

It fails in a specific way. When beam--beam interaction, impedance and nonlinear dynamics act at once, the scalars cease to be independent summaries of one object: a change made to improve one of them alters the distribution from which the others are computed. The scalars need not become inaccurate. The failure is one of feasibility: constraints imposed one process at a time are not guaranteed to be jointly satisfiable. A design can therefore satisfy every requirement it was given and still be short of the performance the requirements were meant to describe.

We take the distribution $\rho(x,p_x,y,p_y,z,\delta)$ as the object and ask two questions of it, one at each end of the workflow: how to specify it when designing a ring, and how to determine it when measuring one. Both are answered within one formalism, which is what this section sets out.

\subsection{Two decompositions}

\textbf{Designing: eigenmodes.} For linear coupled motion the one-turn map is symplectic and admits a normal-form decomposition into eigenmodes (dynamical modes, distinct from the cavity field modes such as $\mathrm{TM}_{020}$ that appear in Sec. V); the global parameters of the ring are the parameters of those modes.

\textbf{Reading: moments.} Instruments do not return a distribution. They return weighted integrals of it: a pickup with a dipole field pattern returns a first moment, one with a quadrupole pattern a combination of second moments, a cavity with a monopole pattern a zeroth moment of the longitudinal distribution. The natural coordinates of measurement are therefore the moments.

The two decompositions are dual in a precise sense: eigenmodes are the coordinates in which the dynamics is diagonal, moments are the coordinates in which the measurement is diagonal. Design is diagonal in the first; measurement is diagonal in the second; and the two stop coinciding once coupling is strong. A large part of the practical difficulty of a coupled ring is this mismatch: the quantity the design controls, an eigenmode parameter, is not the quantity the diagnostic reports, a moment or a combination of moments. Diagnoses that work in the decoupled regime often fail here for a reason that has nothing to do with hardware quality.

This framework places the two in one frame and takes their mismatch as the starting point for the statements in Sec. II D. When the mismatch is absorbed into a shift of the parameters and the data are still reproduced, the loop has converged on the wrong object: we call this state \emph{false closure}, and the framework decides whether a given channel set admits it. The framework can therefore predict, for a given configuration, which moment combinations can be determined and which kind of structural error can be separated from them.

\subsection{The closed loop}

Let $\mathcal{D}$ denote the design optimizer, which maps a performance target to a parameter set under the constraints imposed by the simulator; $\mathcal{S}$ the simulator, which maps parameters to predicted observables; and $\mathcal{M}$ the measurement system, which maps a predicted distribution to the vector of channel readings. The loop is the composition

\begin{equation}
\mathcal{G}=\mathcal{M}\circ\mathcal{S}\circ\mathcal{D}
\tag{1}
\end{equation}

closed by feeding the residual between the predicted and measured channel vectors back to $\mathcal{D}$ or to $\mathcal{S}$.

Three conditions must hold for the loop to close on the physical state. They are not independent, and each fails in a way that is recognizable in practice.

\textbf{(i) Output compatibility.} The variables produced by $\mathcal{D}$ must lie in the channel space of $\mathcal{M}$. A design that optimizes a quantity no diagnostic resolves leaves the loop open, however accurate the simulation. In practice this condition is violated quietly: the surrogate model carries the variable, the machine does not.

\textbf{(ii) Resolution compatibility.} $\mathcal{S}$ must be trustworthy at the resolution $\mathcal{M}$ achieves. A simulator whose predictions are coarser than the measurement cannot distinguish a model error from a numerical one, and the residual will be dominated by the simulator.

\textbf{(iii) Attributability.} The residual must be attributable to a definite cause. If the same residual can be produced both by a parameter change and by a structurally wrong model, the loop converges to whichever is cheaper, in practice the parameter change. The fitted parameters then absorb the structural error, and the loop closes on a model that fits and is wrong.

Conditions (i) and (ii) are routinely discussed in the design and commissioning literature; the third is usually left implicit. It is the one this paper treats explicitly, and the one that decides whether a loop that has converged has converged to the machine. Fig. 1 places them on the loop.

The loop is evaluated in a single pass here. The criterion is defined for a fixed configuration and a declared discrepancy basis, and it is meant to be called inside a design iteration that an external optimizer drives; the rule that turns a residual into a design change is not part of the framework, and at the design stage there is no measured residual to feed back. The framework supplies the number that such an iteration would compare against a budget.

\begin{figure*}[t]
\centering
\input{figs/fig1_loop.tikz}
\caption{The loop $\mathcal{G}=\mathcal{M}\circ\mathcal{S}\circ\mathcal{D}$, closed by feeding the residual back to $\mathcal{D}$ or $\mathcal{S}$; the three coordination conditions are defined in Sec. II C.}
\label{fig:1}
\end{figure*}
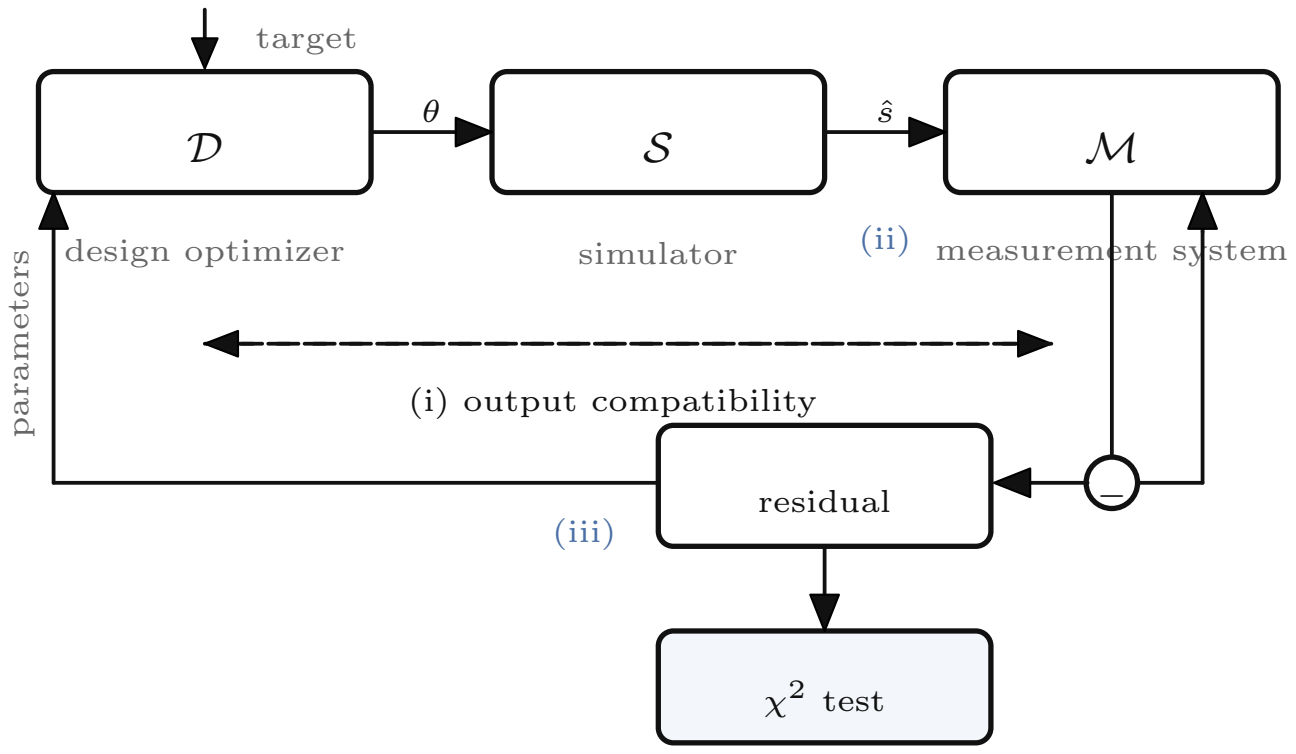

\subsection{Three questions, three propositions}

Within the loop, three questions have decidable answers in a local linear setting, where local linear means a first-order expansion of the Jacobian at the operating point and not a weak nonlinearity: under strong nonlinearity the expansion is refreshed within a trust region (A5). We state them here and prove them, with their limits, in Appendix A. The three questions of Sec. I are answered in order: visibility by Proposition 1, separability by Proposition 2, and determination and the choice of configuration by Proposition 3.

Table I collects the symbols used throughout.

\begin{table*}[t]
\centering
\caption{Symbols used in the main text and in Appendix A.}
\label{tab:I}
\begin{tabular}{p{0.22\textwidth}p{0.66\textwidth}}
\hline
Symbol & Meaning \\
\hline
$\theta$ & model parameters, $p$ in number \\
$\varphi$ & discrepancy parameters, $q$ in number \\
$M(\theta)$ & channel prediction of the model \\
$\delta(\varphi)$ & model discrepancy, entering additively \\
$J_\theta,\ J_\varphi$ & Jacobians of $M$ and $\delta$ \\
$P$ & projector orthogonal to $R(J_\theta)$ \\
$A$ & measurement operator, $s=Am$ \\
$R(\cdot)$ & range (the column space); the estimable set of the measurement operator $A$ is $R(A^{\top})$ \\
$\sigma_{\min}(PJ_\varphi)$ & smallest projected singular value \\
$\theta_F$ & Friedrichs angle between $R(J_\theta)$ and $R(J_\varphi)$ \\
$\cos^{2}\theta_F$ & contraction per alternating cycle \\
$\delta_{\min}$ & detectable level at power $\pi$ \\
$\delta_M$ & distance from the truth to the prior manifold \\
\hline
\end{tabular}
\end{table*}

Let m be the vector of moments, K the number of channels, $\theta$ the p parameters of the model $M(\theta)$ and $\varphi$ the q parameters of the discrepancy $\delta(\varphi)$, which enters the channel prediction additively. Both act on the linearized residual through their Jacobians, $J_\theta$ = $\partial M/\partial \theta$ and $J_\varphi$ = $\partial \delta/\partial \varphi$, and $P = I - J_\theta J_\theta^{+}$ is the projector orthogonal to the range $R(J_\theta)$.

\begin{equation}
J_\theta=\partial M/\partial\theta,\quad J_\varphi=\partial\delta/\partial\varphi,\quad P=I-J_\theta J_\theta^{+}
\tag{2}
\end{equation}

\textbf{Proposition 1 (what a measurement set can determine).} A channel whose field pattern is a polynomial of total degree n returns one linear combination of the degree-n moments of the distribution. Stacking channels gives a measurement operator A with s = A m, and the moments that a diagnostic set determines are exactly the row space of A. This row space is fixed by the field patterns and the calibration. Noise and bandwidth do not enlarge it: they enter the covariance of the estimates, not the set of estimable functionals. Which moment is read is decided by the multipole content of the field pattern, that is by its order and its azimuthal symmetry; how well it is read is decided by noise, coupling strength and conditioning.

The practical force of this statement is a separation of two accounts that are often conflated. A monitor can be made quieter without becoming able to see a moment it was never sensitive to, and a channel can be added that contributes a genuinely new moment while being noisier than the ones already installed. The second kind of improvement is invisible to a signal-to-noise discussion.

\textbf{Proposition 2 (when a fit can converge for the wrong reason).} Let the channel prediction be $M(\theta)$ and let a model discrepancy $\delta(\varphi)$ enter additively. Parametric and structural error are separable under a given measurement set if and only if, with $J_\varphi$ of full column rank q, the discrepancy Jacobian retains a component outside the span of the parameter Jacobian, $\mathrm{rank}(PJ_\varphi)$ = q with P the projector orthogonal to $R(J_\theta)$. When that condition fails, a displacement of $\varphi$ can be compensated exactly by a displacement of $\theta$, and the loop admits a family of solutions with identical residual. A converged fit then carries no information about whether the model is right. We refer to this state as \emph{false closure}.

\begin{equation}
\mathrm{rank}(PJ_\varphi)=q\iff R(J_\varphi)\cap R(J_\theta)=\{0\}
\tag{3}
\end{equation}

Equation (3) is the separability condition.

The corresponding test is a significance test on the projected residual, with a $\chi^{2}$ null distribution and $K-\mathrm{rank}(J_{\theta})$ degrees of freedom for K channels, a number that is precisely the redundancy of the channel set over the parameter set. A localized residual pattern is a habit of presentation and not the definition, since a localized parameter error remains a parameter error (see Appendix A 4).

\begin{equation}
T=\|Pr\|^{2}/\sigma^{2}\sim\chi^{2}_{K-\mathrm{rank}(J_\theta)}
\tag{4}
\end{equation}

Equation (4) is written for white noise of variance $\sigma^{2}$. With a general covariance $\Sigma$ the whitening map is $W=\Sigma^{-1/2}$, and the construction is repeated in the whitened coordinates: $\tilde{J}_\theta = W J_\theta$, $\tilde{r} = W r$, and the projector is built from $\tilde{J}_\theta$, $\tilde{P} = I - \tilde{J}_\theta \tilde{J}_\theta^{+}$, so that $T = \|\tilde{P}\tilde{r}\|^{2}$. The example of Sec. VI D declares per-channel relative errors, and its numbers are computed in those coordinates.

\textbf{Remark 1 (rank and margin).} The rank in Proposition 2 is a property of the declared pair of a channel set and a discrepancy basis, and it is decided in exact arithmetic: a rank below q means that some direction of $\varphi$ is exactly confounded with $\theta$, and no improvement of resolution recovers it. Numerically the rank is stable from $10^{-4}$ to $10^{-10}$ of the largest projected singular value and changes only at the physically meaningful scale, so the tolerance is a numerical convention and not a way of passing the test. A rank that passes says only that no exact confoundment exists. Whether the smallest projected singular value survives the noise is the second, statistical half of the test, and it is what steps 3 and 4 of Sec. II G compute.

\textbf{Proposition 3 (one angle for both questions).} Whether the discrepancy is identifiable and how fast an alternating fit converges are governed by the same scalar, the Friedrichs angle $\theta_F$ between $R(J_\theta)$ and $R(J_\varphi)$, the smallest principal angle between them. With $Q_\varphi$ an orthonormal basis of $R(J_\varphi)$, sin $\theta_F$ = $\sigma_{\min}(P$ $Q_\varphi)$, so identifiability is $\theta_F$ $>$ 0; with the columns of $J_\varphi$ normalized, $\sigma_{\min}(PJ_\varphi)$ is the sensitivity of the configuration to the declared basis, equal to $\sin\theta_F$ when the columns are orthonormal and falling below it whenever the declared basis is itself sufficiently ill-conditioned; and a block alternating least-squares cycle contracts by $\cos^{2}\theta_F$ per cycle. The two failure modes coincide at $\theta_F$ = 0: the fit stalls and the discrepancy becomes unidentifiable at the same parameter values.

\begin{equation}
\sin\theta_F=\sigma_{\min}(PQ_\varphi),\qquad \rho(M)=\cos^{2}\theta_F
\tag{5}
\end{equation}

This has a consequence for how a diagnostic set should be chosen. If the objective is written as maximizing $\sigma_{\min}(PJ_\varphi)$ subject to a cost budget, then instrumenting a ring stops being a matter of accumulated experience and becomes a constrained design problem, one whose answer can be computed before the hardware is ordered, given the field patterns and the machine optics. Proposition 3 is therefore the operational form of the framework: Propositions 1 and 2 say what a given set of channels can and cannot establish, Proposition 3 says how to choose the set.

Each of the three is stated as a test on the channel set, not as a pattern to be recognized in a residual; Sec. VI B makes the distinction. \textbf{Corollary 2.1 (the loop contracts with the same angle).} In the linearized setting of Sec. II D, with $J_\theta$ and $J_\varphi$ of full column rank, run the loop in alternating least-squares form,

\begin{equation*}
\begin{aligned}
\theta^{i+1}&=\operatorname*{argmin}_{\theta}\|s-J_{\theta}\theta-J_{\varphi}\varphi^{i}\|,\\
\varphi^{i+1}&=\operatorname*{argmin}_{\varphi}\|s-J_{\theta}\theta^{i+1}-J_{\varphi}\varphi\|.
\end{aligned}
\end{equation*}

Then $\varphi^{i+1}=M\varphi^{i}+c$, with M = I $-$ $J_\varphi^{+}P$ $J_\varphi$ and c = $J_\varphi^{+}Ps$, and three things follow: (i) M is similar to a symmetric positive semi-definite matrix with spectrum $\{\cos^{2}\theta_i\}_{i=1\ldots q}$, so $\rho(M)$ = $\cos^{2}\theta_F$; hence $\rho(M)$ $<$ 1, uniqueness of the fixed point, and convergence from an arbitrary starting point are all equivalent to $\theta_F$ $>$ 0, i.e. to $\mathrm{rank}(PJ_\varphi)$ = q; (ii) the contraction per cycle is $\cos^{2}\theta_F$ = 1 $-$ $\sin^{2}\theta_F$, so for small $\theta_F$ $(\theta_F$ $\lesssim$ $10^{\circ}\text{--}20^{\circ})$ the number of cycles needed to reach a tolerance $\varepsilon$ grows as $\log(1/\varepsilon)/\sin^{2}\theta_F$, and the quantity that sets the power of the test also sets the cost of the iteration; (iii) at $\sin\theta_F$ = 0 the fixed points form an affine set of dimension q $-$ $\mathrm{rank}(PJ_\varphi)$, equal to $\dim(R(J_\theta)$ $\cap$ $R(J_\varphi))$, and every point of it reproduces the same residual, which is the false closure of Sec. VI. The proof is in Appendix~\ref{app:proof-c21}.

\textbf{Corollary 2.2 (reconstruction with a prior).} Let $\rho$ be a distribution in a truncated moment space V of dimension N, let A be a measurement operator of rank r, and let a prior restrict the reconstruction to a manifold M with tangent space $T_\rho$ M at the true distribution. The reconstruction is well posed exactly when $R(A^{\top}) + T_\rho M = V$, and any reconstruction $\hat\rho\in M$ obeys the irreducible lower bound $\|\hat\rho-\rho\|\ge\delta_M=\mathrm{dist}(\rho,M)$. Writing the orthogonal split $\|\hat\rho-\rho\|\le\|P_{R(A^{\top})}(\hat\rho-\rho)\|+\|P_{R(A^{\top})^{\perp}}(\hat\rho-\rho)\|$, the first term is limited by the smallest nonzero singular value $\sigma_{\min}(A)$ against the noise, while the second is fixed solely by the prior and reduces to $\|P_{R(A^{\top})^{\perp}}(\rho-\rho_M)\|\le\delta_M$ at the closest point $\rho_M\in M$, which no amount of data or iteration removes. In counting form, $\mathrm{rank}(A)+\dim M\ge N$: a prior that does not cover the codimension N $-$ r of $R(A^{\top})$ leaves that many directions fixed by the prior alone, and a prior-free reconstruction needs rank(A) = N. The generative priors used in phase-space reconstruction are of this kind: the training distribution or the architecture supplies M, and a reconstruction constrained to that range cannot recover a shape outside it, however many iterations are run. The proof is in Appendix~\ref{app:proof-c22}.

\subsection{Scope of the framework}

Three limits bound what is claimed here.

First, the mathematics is prior work. The multipole expansion, the separability structure of calibration problems, the lack-of-fit statistic and the alternating-projection rate are all established, and Appendix A attributes each. This paper proposes a mapping of the accelerator measurement problem onto them, and a use of them: as criteria for a measurement set and as an objective for its design.

Second, the statements are local and finite-dimensional. They are first order in deviations from an operating point; identifiability is relative to a declared discrepancy basis, while the physical discrepancy is infinite-dimensional; and the measurement operator is idealized, with truncation and cross-block leakage bounded but nonzero. Appendix A records the three limits and what has to be reported to keep each statement honest.

Third, the worked examples are compressions of previously published work and are identified as such where they appear. Their role is to show that both ends of the loop can be closed in practice, and none of them enters the propositions: Propositions 1-3 depend only on the channel set and the declared basis. The design-side instance of Sec. IV is not a premise of the framework; it shows that the same projection structure appears at the design end, where the distribution is written. Although the worked examples are electron storage rings, the algebraic criteria of Sec. II D depend only on the linear response and the measurement operator, and they apply in the same local linear setting to synchrotrons, accumulator rings, and hadron rings (as reflected by the Booster and Spallation Neutron Source connections in Sec. VII D).

\subsection{Computing the criterion}

Proposition 2 states a condition; at a declared tolerance, with the noise budget carried by $\sigma_{\min}$, that condition becomes the criterion computed here.

Nothing in Sec. II D needs a tracking campaign. Three choices fix the computation, and each has a default.

\textbf{The basis.} The discrepancy basis is a modeling decision that has to be declared, because identifiability is relative to it (A4). Three families cover most cases: element-local, a gradient or skew error on a named element; family-wise, one scalar multiplying the design gradient over a group, which is the choice a fitting procedure of the kind discussed in Sec. I makes; and instrumental, one gain per monitor, one gain per corrector, one detuning per cavity. The first is the finest and gives the largest q. The second is what a fit with few degrees of freedom can identify. The third is where false closure usually begins, because a gain error and a gradient error displace the same readings. A monitor's reading is the electrode signal multiplied by a calibration factor; a departure of that factor from nominal is a gain error, one per monitor. The split between theta and phi divides one list of elements: what has a knob and is to be fitted goes into theta, what has no knob and is to be attributed goes into phi, and the same quantity (a monitor gain, say) can fall on either side depending on what this calibration fits.

\textbf{The columns.} For linear optics $J_\varphi$ is built from the design Twiss functions analytically, with no re-tracking. A gradient error of unit strength at $s_l$ shifts the closed orbit at a monitor by the standard closed-orbit Green function, proportional to the beta product at the two points weighted by the phase advance between them, and the same function gives the corresponding response-matrix column. The column of a monitor gain is simpler still: it is the nominal reading itself, since $\partial s_k/\partial g_k = s_k/g_k$. Both are first order in the error, which is the approximation the propositions are stated in.

\textbf{The cost.} One traversal of the design optics gives every column, and what remains is dense linear algebra: the projection of $J_\varphi$ orthogonal to $J_\theta$, and an SVD of the projected matrix, whose width is q. On the 885 m design lattice of Sec. VII A (1,812 elements, 418 quadrupoles, one monitor per quadrupole, 209 correctors per plane) the channel space has 174,724 entries (the diagonal blocks of the $2\times2$ response matrix) and q = 418. Both operations are standard dense linear algebra, scaling with the number of channels and the dimension of the discrepancy, so the reader can estimate the wall time on their own hardware. A tracking Jacobian costs one tracking run per column.

\textbf{The radius.} The test holds while $\|J_{\varphi}\Delta\varphi\|$ stays well below $\|s\|$. The same Jacobians give that ratio, so the radius is reported together with the test: in the example of Sec. VI the identified strength is biased by about 15\% at $\Delta\varphi$ = $\kappa_{0}$, which is where the trust region of that example ends.

\subsection{Using the criterion in five steps}

\begin{enumerate}
\item Write down $J_\theta$, $J_\varphi$ and the noise covariance for the configuration, declaring the basis.
\item Compute $\mathrm{rank}(PJ_\varphi)$ at the declared tolerance. A rank below q is not a small number; it is a configuration in which the discrepancy cannot be attributed whatever the noise, so change the basis or the channel set before going further.
\item Compute $\sigma_{\min}(PJ_\varphi)$ under the declared normalization of $J_\varphi$ (Remark 2), the computable surrogate for $\sin\theta_F$ (the general form is $\sigma_{\min}(P$ $J_\varphi$ $G_\varphi^{-1/2}))$, and from it $\delta_{\min}$ = $\sqrt{\lambda_\pi}/\sigma_{\min}$, the smallest discrepancy strength that the configuration detects with power $\pi$ in its worst direction, where $\lambda_\pi$ is the non-centrality at which a non-central $\chi^{2}$ with $K-\mathrm{rank}(J_{\theta})$ degrees of freedom reaches power $\pi$ at level $\alpha$. $\delta_{\min}$ carries the units of $\varphi$ and is the number to compare with the error size one expects; it is a worst-direction bound, so the power realized for a particular direction of $\varphi$ is at least as large, as the simulation of Sec. VI D shows.
\item Report the spectrum as well. The number of directions with $\delta_i$ $\le$ $\varepsilon$ at the target resolution $\varepsilon$ is what the configuration can attribute at that resolution, and a configuration is attributable at $\varepsilon$ when that number equals q.
\item If the power is short, use Proposition 3 to ask which added channel raises $\sigma_{\min}$ the most, and repeat. The answer names a channel to add. The verdict is then a comparison: $\delta_{\min}$ against the error level one fears. A configuration whose $\delta_{\min}$ is below that level can be trusted to that extent; a larger $\delta_{\min}$ cannot, and that is known before the machine is built.
\end{enumerate}

The detectable level that enters step 3 is

\begin{equation}
\delta_{\min}=\sqrt{\lambda_\pi}\,/\,\sigma_{\min}(PJ_\varphi)
\tag{6}
\end{equation}

\textbf{Remark 2 (normalization).} $\sigma_{\min}(PJ_\varphi)$ depends on the column scaling of $J_\varphi$, so without a declared normalization the objective is undefined. In the design-lattice audit of Sec. VII A the columns are derivatives with respect to the gradient error $\Delta k_1$ and the skew error $\Delta k_s$, in m$^{-2}$, with the magnet length carried inside the column; the thin-lens example of Sec. VI D instead uses integrated strengths in m$^{-1}$. The detectable level $\delta_{\min}$ carries the same units as the declared error. $\theta_F$ is an estimate, through $J$ evaluated at $\hat\theta$, and must be reported with a bootstrap interval. The contraction statement is local; it does not assert global convergence of the nonlinear loop.

\section{The assumptions behind the framework}

The three questions of Sec. I are answered by Propositions 1--3, proved under A1, A2, A4 and A5 (Appendix A). A3 states that several dynamical processes share the same beam parameters; the joint design problem of Sec. IV rests on that sharing. This section checks whether the five assumptions hold in the accelerator setting.

\textbf{(A1) Linear response.} A channel returns a weighted integral with a polynomial weight of degree $n_k$. In the model of Sec. VI this holds exactly, since the moments are linear in the map and the differences are exact to the step; on a ring it holds up to multipole truncation, which Appendix A records as a systematic error.

\textbf{(A2) Additive noise.} Gaussian and independent is what Sec. VI assumes and what a ring only approximates, since gain drift and inter-turn correlations are not white. The propositions require a known covariance: whitening is a fixed linear map applied before the projection, so correlated noise costs accuracy and not structure.

\textbf{(A3) Non-product feasibility set.} The effects of several dynamical processes share the same beam parameters: the same bunch length enters the impedance budget and the Touschek lifetime, the same pair of IP beta functions enters the luminosity, the beam-beam tune shift and the dynamic aperture. Fitting their constraints into one iteration is a recognized modeling need \cite{r51}; the framework of this paper makes the feasibility of such an assembly decidable before the machine is built.

\textbf{(A4) Finite-dimensional discrepancy.} The discrepancy is truncated at q parameters, so identifiability is relative to a declared basis. In the ring the basis is a choice, made in Sec. II F and declared in Sec. VII A. A material property is the most concrete form the assumption can take.

\textbf{(A5) Locality.} All statements are first order in the deviation from an operating point. This one is measured: Sec. VI D reports the amplitude at which the first-order prediction of the size response is off by 15\%, which is where the trust region ends.

Under (A1), (A2), (A4) and (A5), Propositions 1--3 follow mathematically in Appendix A and are tested statistically in Sec. VI.

\section{Designing the coupled phase space: a joint solution and two levels of fidelity}

\subsection{Why the sequence decouple-then-verify stops working}

A high-luminosity collider is designed in stages: global parameters from scaling laws, an optics built to them, nonlinear correction, tracking to verify. Each stage optimizes a few variables with the others held at their current values. Where coupling is weak this is nearly correct, because the cross-terms are perturbative. In the strongly coupled regime the variables are shared (A3): at a crab-waist interaction point the vertical beta function appears in the luminosity, in the hourglass condition, in the beam-beam tune shift and, through the chromaticity of the final doublet, in the momentum acceptance. A value chosen to help one constraint moves the others by amounts comparable to their margins, the results of the separate procedures need not lie in the joint feasible set, and S.1 gives a one-variable, two-objective instance in which they do not. The failure is invisible in the design report: every requirement can be met, each by the procedure responsible for it, and the machine can still fall short of the performance the requirements were meant to describe. This is the design-side counterpart of Sec. II A. SuperKEKB, the only crab-waist collider in operation, reports a peak luminosity of $5.319\times10^{34}$ $\mathrm{cm}^{-2}$ $\mathrm{s}^{-1}$ \cite{r10}, so the regime described here already operates.

\subsection{A joint solution}

The instance is a 2 GeV tau-charm collider with a one-fold crab-waist layout \cite{r11}. Its lattice delivers the design luminosity of $1.1\times10^{35}$ $\mathrm{cm}^{-2}$ $\mathrm{s}^{-1}$ with a Touschek lifetime of about 600 s in the configuration with all interaction-region octupoles enabled.

A parameter-level model that contains no lattice comes first. Its variables are the global quantities: circumference, emittance, beta functions at the interaction point, momentum compaction, rf voltage, beam current, bunch population, bunch length. Its constraints are analytic: the luminosity with hourglass and Piwinski factors, the beam-beam tune-shift limit, the intrabeam and Touschek thresholds, single-bunch impedance limits, and the requirements that the synchrotron tune exceed the horizontal beam-beam tune shift and that the rf acceptance exceed the momentum acceptance. The model is solved as a multiobjective problem and its output is a table of targets, one row per parameter with the constraint that produced the row attached to it, which is the practical form of condition (i) of Sec. II C (design output must lie in the channel space the measurement side can resolve). Condition (ii) is absent here, since the resolution of the model is the accuracy of its scaling laws.

The optics is then built so that one nonlinearity can be adjusted at a time, but a crab-waist interaction region does not offer this convenience: the leading geometric terms of the crab-sextupole pair cancel for on-energy particles near the axis, and the cancellation degrades with momentum deviation and betatron amplitude, so the optics between the two crab sextupoles must be as transparent as possible. Transparency is produced by two corrections that must stay separate: chromaticity, controlled to third order by sextupole pairs placed where dispersion and beta functions allow local correction, and detuning, whose sources are the kinematic term in the final drift, the fringe fields of the final doublet, the finite length of the $-I$ sextupole pairs and dedicated octupoles. If the two are not separately controllable, a lifetime residual has two causes with the same signature and the designer cannot tell which correction to apply, which is condition (iii) (attributability) at design time.

Next comes the two-level split of fidelity: the analytic surrogate is used only for what it can carry (phase advances, driving terms), tracking only for what needs dynamics (aperture, lifetime), and the analytic level is made to defer to the tracked one. Stage 1 optimizes against analytic surrogates: resonance driving terms, the first-order Montague function at the interaction point and the chromatic beta-beating coefficients. Stage 2 optimizes against tracking: the same magnets, the phase advances held at their stage-1 values, and the objectives the on-momentum dynamic aperture and the Touschek lifetime; to keep the cost bearable, four preselection criteria admit only lattices with adequate momentum acceptance and lifetime. These preselection thresholds are the operational form of condition (ii) (the simulator is trustworthy at the resolution the measurement achieves): they state where the surrogate is trusted to rank candidates, and are fixed and checkable before the expensive level is entered. The division of labor is not only cost: a resonance driving term is analytic, while the dynamic aperture and the lifetime are emergent properties of the tracked map that no surrogate computes. The two levels do not agree on the answer, which is the evidence that the split is doing work: on three representative lattices, stage 1 gives Touschek lifetimes of 180, 320 and 310 s, a near tie between the second and third; after tracking, the same three lattices give 260, 540 and 600 s, and their order is reversed: the configuration the surrogate ranks second is the one tracking ranks first (Fig. 2). A single instance establishes something narrower, and sufficient here: the level at which a quantity is computed decides which design is selected.

\begin{figure*}[t]
\centering
\input{figs/fig2_twolevels.tikz}
\caption{Touschek lifetime for the three representative lattices of Sec. IV B at the surrogate level (circles) and after tracking (squares). The surrogate gives 180, 320 and 310 s, so the second and third lattices are a near tie; tracking gives 260, 540 and 600 s and reverses their order.}
\label{fig:2}
\end{figure*}
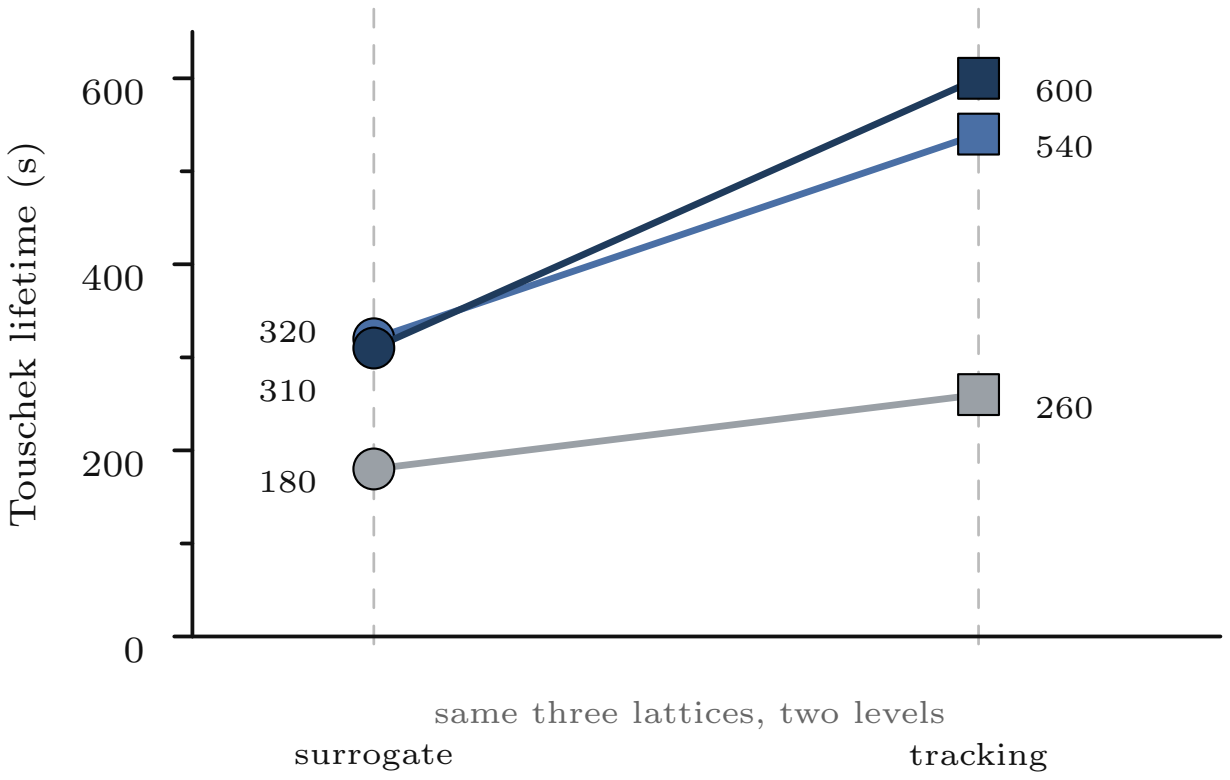

\subsection{What the instance establishes}

Three things are established by this. The joint parameter solution survives translation into a full lattice without violating a constraint, which the sequential procedure cannot guarantee. The two-level optimization changes design decisions and not only numbers. And the lifetime and the design luminosity stand together: a conventional design \cite{r12,r13} may require sacrificing peak luminosity for a longer lifetime. Its linear optics, evaluated at the 418 quadrupoles, are the input to the diagnostic calculation of Sec. VII A: the Jacobians there are computed on this solution, not on a generic lattice.

\section{Reading the coupled phase space: what a diagnostic set can and cannot determine}

\subsection{The rank is set by the field pattern, not by the hardware}

On the reading side, the question is what a given set of instruments can determine. Proposition 1 answers it: an instrument returns the weighted integral of the distribution over its own field pattern, so the functionals the set can determine are the row space of the matrix whose rows are the expansion coefficients of those patterns.

In words, the moments a diagnostic set can see are fixed by the multipole content of its field patterns and by nothing else. A monopole pattern returns the zeroth moment. A dipole pattern returns a first moment. A quadrupole pattern of the form $x^{2}$ $-$ $y^{2}$ returns the single combination $m_{20}$ $-$ $m_{02}$ and cannot return $m_{20}$ and $m_{02}$ separately. Signal-to-noise ratio, bandwidth, integration time and the type of resonator do not appear in this list, because they are not in the matrix.

The block structure sharpens the point. For homogeneous patterns the matrix is block diagonal by order, so a channel of order n contributes only to the block of that order. More channels of the same order cannot reach a new block; they add rows to a block that is already spanned. To determine a moment of a different order one has to change the field pattern, not the electronics.

The coupled regime is where the rule stops being a formality. In a decoupled beam the second moments that matter are $m_{20}$ and $m_{02}$, and the transverse emittances follow from them. In a coupled beam the information that separates genuine coupling from a change of emittance sits in the off-diagonal moment $m_{11}$, and no pattern aligned with the transverse axes returns it. A set made of dipole channels and one quadrupole orientation returns $m_{10}$, $m_{01}$ and the single combination $m_{20}$ $-$ $m_{02}$, so a diagnostic set that is complete for a decoupled beam is rank-deficient for a coupled one, and the deficiency is structural: no improvement of resolution repairs it. Recovering $m_{11}$ requires a rotated quadrupole field pattern (2xy); improving monitor resolution does not supply it. Section VI D shows that two such pickups provide the missing direction. The block argument groups moments by order and symmetry; the transverse x--y pair is the one family fully computed in Sec. VI D. The moments of collective effects (space charge, impedance, beam--beam) group by the same rule, but this paper does not compute numbers for them. Longitudinal moments are usually obtained on a ring by direct-imaging instruments such as a streak camera: each pixel has a window-function weight (Appendix A 1), and its output, decomposed into moments (unnormalized moments being linear combinations of it), is read into the channel vector together with the output of cavity-type channels. The rank and detectability criteria below therefore hold for every family of the six-dimensional moment space; the transverse family is the one for which numbers are given.

The consequence is a claim about the framework: the field patterns must be chosen so that the off-diagonal block is spanned. This is a statement about what to install, made before any question of signal quality arises; building that set on a running ring is separate work.

\subsection{Rank and variance are separate accounts}

The second half of Proposition 1 is a statement about noise. With additive noise of variance $\sigma^{2}$, the best unbiased estimate of a functional $u^{\mathsf{T}}m$ has variance $\sigma^{2}u^{\mathsf{T}}(A^{\mathsf{T}}A)^{+}u$; reducing $\sigma$, averaging longer or narrowing the bandwidth moves that number and leaves the row space untouched. A channel with a poor signal-to-noise ratio but a new multipole order adds rank and is worth its cost; one with an excellent ratio and an order already present adds only precision.

Purely experience-driven engineering practice may merge the two. A specification written as a resolution mixes a statement about which moment is measured with a statement about how well, and the two are then optimized together. Separating them changes what a diagnostic upgrade should be asked to deliver, and it explains a recurring disappointment: an instrument that is better by every conventional metric can leave a reconstruction exactly as ill-posed as before.

Rank alone is not the whole of it. A full-rank matrix can be nearly singular, and then the reconstruction amplifies noise even though every functional is formally estimable: the rank fixes the dimension of the estimable subspace, and the condition number bounds the noise amplified inside it, so a full-rank but ill-conditioned set behaves in practice like a rank-deficient one. That is why conditioning decides as it does on the design side (Sec. II D), and why the requirement is stated as full rank together with acceptable conditioning, and not as rank alone.

\subsection{High-resolution implementations on linacs}

Two implementations show that the rule is not a formality, both on linear machines. A monopole-mode cavity in the $\mathrm{TM}_{020}$ mode times the bunch (the first longitudinal moment, the arrival time) and quotes 50 fs at a signal-to-noise ratio above 70 dB, from a design and bench study \cite{r14}. A quadrupole cavity in the $\mathrm{TM}_{220}$ mode returns a second moment and, at 350 pC, measured the quadrupole moment to 0.034 $\mathrm{mm}^{2}$ with an estimated energy-spread resolution better than $10^{-5}$ \cite{r15}. For a linac, a field pattern of a given order therefore returns a moment of that order at a resolution worth having.

\subsection{Native channels in a storage ring}

A storage ring has a different problem: the channels that exist there were installed for orbit measurement and feedback, not for reconstructing moments, and the question is which of them can be read as moments without adding anything to the machine.

Dipole channels are everywhere. A beam position monitor returns a first moment at almost no cost in impedance, and a ring has tens or hundreds of them. Quadrupole channels exist as electrode-type pickups, whose spectrum contains both a dipole and an envelope mode, so that a second-order coherent mode can be obtained without perceptibly perturbing the beam \cite{r16}. The same electrode, read statically, responds to the incoherent second moment of the beam; the coherent-envelope language refers to the oscillating mode used for optics measurement.

Counting alone does not determine what such a diagnostic set can do. At a single location there are (n+1)(n+2)/2 moments of total order at most n, while each pickup contributes one row, so counting can neither guarantee nor exclude full rank: the question is which rows are obtained. A ring supplies first moments in abundance, one per monitor and per bunch, which constrain the centroid without touching the second-moment block.

Three classes of moment channel exist in a ring: dipole (beam position monitors), quadrupole (pickups) and the higher-order modes of cavities. Accelerating cavities and passive harmonic cavities contain higher-order modes whose field patterns are multipolar and whose impedance the machine has already budgeted. The mode spectrum of a single-cell ring cavity has been measured \cite{r17}, the diagnostic use of higher-order modes in superconducting accelerators has been demonstrated \cite{r18}, and the modes of third-harmonic cavities at FLASH have been used to extract the beam position with about 20 $\mu\mathrm{m}$ resolution over four cavities \cite{r19}.

The value of such a cavity is usually counted by its design purpose (lifetime, stability), and the framework points out a second value: a multipolar field pattern whose impedance is already accounted for is also a readable moment channel. For a cavity that does not yet exist, the mode spectrum, the multipole order of each mode and the impedance are outputs of the design computation, which is exactly the input this framework needs: the channel inventory of a future ring can be written down before the ring is built. The fourth-harmonic cavity studied for the HLS-II upgrade is an instance, with the bunch lengthening and the mode-driven instability both computed \cite{r20}; in an operating ring the same cavity appears with a designed impedance and a measured effect, an idle superconducting third-harmonic cavity at ELETTRA lengthening the bunch and raising the lifetime by more than a factor of three in user operation \cite{r21}.

\subsection{The impact of the impedance budget}

On a linac the coupling to a monitor can be increased almost freely: a larger aperture, a shorter distance to the beam, a longer integration time or a colder receiver each improves the signal-to-noise ratio, and none enters a machine budget, because there is no multi-turn beam to disturb.

A ring differs. A small-aperture monitor cavity adds parasitic loss proportional to the beam current; its higher-order modes drive coupled-bunch instability; its heating deforms the geometry and drifts the calibration. These enter the budget directly, as heat load, instability thresholds and emittance growth. Therefore, the coupling that improves the signal-to-noise ratio on a linac is a cost in a ring.

The consequence is a restriction on the available knobs. Signal-to-noise ratio cannot be bought with stronger coupling, so the remaining choices are which field pattern to use and how to post-process what it returns. The framework is merely convenient on a linac and structural in a ring: accelerating cavities provide the beam power, and passive harmonic cavities are installed for lifetime or stability, neither costing extra.

\subsection{A mechanism-driven example}

The rule also has a second form: a channel is chosen by the physics it must resolve, and a detector that meets every number while resolving the wrong mechanism resolves nothing. The beam loss system of the Hefei Advanced Light Facility (HALF), for instance, was specified from the loss mechanisms computed in Geant4 and FLUKA together with the detector response \cite{r22}.

\section{Analysis of false closure in the closed loop}

\subsection{The failure mode}

Secs. III--V assumed that the loop converges to something true. Sec. III argued that these are reasonable assumptions in a real ring; this section establishes the statistical properties of the test itself on a controlled model in which the assumptions hold exactly (A1, A2, A4, A5; not A3). The second question of Sec. I asks whether it can be trusted when it does, and there is a way for a loop to converge to something false: because the failure leaves the residual small, it is invisible to the check that the loop naturally performs on itself. By Proposition 2, whenever $R(J_\varphi)$ $\subseteq$ $R(J_\theta)$, a parameter shift absorbs the structural error to first order at zero cost in the residual (Appendix A 4).

One consequence follows. A converged calibration is not a validated one, because the residual measures fit and fit is exactly what the failure preserves; on the other hand, the failure does not require an unlucky coincidence, only that the structural correction lie in the span of the parameter sensitivities, which is the usual situation when the parameter set is rich and the discrepancy is smooth.

Evidence sufficient to judge a calibration trustworthy comes in grades. The weakest is a small residual, which this failure preserves by construction, so it cannot rule out false closure. The middle grade is the test of this section: using data already at hand, it gives a significance test that can reject the hypothesis of no structural error and yields the smallest discrepancy level $\delta_{\min}$ the configuration can detect, but it cannot confirm the model correct. The strongest is a successful prediction of a measurement the fit never saw, a standard already adopted to validate generative phase-space reconstructions \cite{r23,r24}. Sec. VI D fits one set of channels and scores a channel the fit has never seen: the instance is evidence about the criterion itself, not about any real ring.

Statistics has met this before: Arendt et al. separate calibration, model discrepancy and identifiability, and show that a discrepancy fitted jointly with parameters can be non-identifiable \cite{r26}; the Kennedy--O'Hagan formulation removes that indeterminacy through the prior \cite{r27}, and Tuo and Wu ask when the resulting prediction stays consistent \cite{r28}. Systems biology reaches the same conclusion from parameter-state symmetries \cite{r29}. Identifiability is therefore a property of the diagnostic configuration, not of the model alone; this paper turns it into a computable basis for accelerator diagnostics (rank, $\sigma_{\min}$, $\delta_{\min})$ and a design objective.

The near case is the one that matters in practice. Exact inclusion of subspaces is a knife edge; a small Friedrichs angle means near-inclusion, and near-inclusion means the estimate can sit far from the truth while the residual grows only slightly. Proposition 3 makes this quantitative, since the same angle that measures separability also measures how fast the alternating fit separates the two effects. A convergence that needs many rounds is therefore a warning that the two effects are close to being confounded.

\subsection{The residual test and its null distribution}

The framework offers a test method. Let r be the residual at the fit, P the projection off the parameter subspace, and $T=\|P r\|^{2}/\sigma^{2}$. Under the null hypothesis of no structural error, with noise of variance $\sigma^{2}$, T is distributed as $\chi^{2}$ with $K-\mathrm{rank}(J_{\theta})$ degrees of freedom for K channels, those degrees of freedom being the redundancy of the channel set over the parameters. Under a structural error $\Delta\varphi$ the statistic is non-central, with non-centrality proportional to $\|PJ_{\varphi}\Delta\varphi\|^{2}$. The test is the significance of the component of the residual that lies outside the parameter subspace, and its power grows with the part of the structural error that the parameters cannot mimic.

Two qualifications: Assumption (A4) parameterizes the discrepancy with q parameters while the true discrepancy is infinite-dimensional, so identifiability is always relative to the chosen parameterization; without stating it, a claim of identifiability has no meaning here. And $\sigma$ is rarely known independently, so estimating it from the same residual turns the statistic into a ratio with an F distribution; the threshold moves, the logic does not.

The test can reject a model. A pass leaves the model untested: it says only that the configuration cannot see a discrepancy of this size under the current noise.

\subsection{Choosing the diagnostic configuration}

The reason this is more than a caution is that the quantity in the test is a design variable. With the columns normalized, $\sigma_{\min}(PJ_\varphi)$ is the sensitivity of the configuration to the declared basis, equal to $\sin\theta_F$ when that basis is orthonormal; the separability of a configuration is therefore read from the smallest singular value of the projected discrepancy Jacobian. Maximizing the smallest singular value is a max-min problem, and it is the natural form of the configuration question: choose the channels and their locations so that the worst-case structural error is as visible as possible, subject to a cost budget. In the language of experimental design this is an E-optimal criterion applied to the discrepancy, with the model parameters treated as nuisance parameters, since it maximizes the smallest singular value of the information the discrepancy leaves, and it is a better-posed objective than maximizing sensitivity to $\theta$, because sensitivity to $\theta$ is what the ring already has.

The problem is sequential: the optimal configuration depends on which discrepancy directions are plausible now, and that assessment changes as data arrive. The statistics literature holds the machinery: Huan, Jagalur and Marzouk review the formulations and their computation \cite{r30}, and Liu, Maini and Baker give a recipe for design under practical identifiability with model discrimination as the objective \cite{r31}. We do not re-derive that machinery. The framework contributes the quantity to be optimized and the reason it is the right quantity.

Applied to a ring, this is the design counterpart of the selection rule of Sec. V. The choice of channels concerns the field patterns that span the block the parameters cannot reach, and the objective above is what makes that statement quantitative.

\subsection{A controlled model, and the experiment that would settle the rest}

Two outcomes would damage the test: firing on an error that is purely parametric, and failing to fire on a structural error whose component outside $R(J_\theta)$ is known to be large. Sec. VI D tests both on a system in which every quantity is known exactly, so that the test's statistical properties (its null distribution and its nominal false-alarm rate) can be checked without being confounded by model error; whether the framework is computable on a real lattice is checked in Sec. VII A, and the injection-and-test experiment on the machine itself is the one defined in Sec. VII B, which remains open. The three roles are kept apart on purpose: the controlled model answers whether the test has the statistical properties claimed, the real lattice answers whether the criterion can be computed from a design optics table, and a machine injection answers how far the linearization (A5) survives at a known injected amplitude. A tracking simulation of the same injection can answer a weaker version of the third question, at the cost of assuming that the tracking model is the truth, which is the very thing the test is designed to check.

The model of Fig. 3 is a four-dimensional thin-lens ring of six cells, 16.8 m long, with tunes (1.314, 0.811) and beta functions of 2.21 m and 20.6 m at the reference monitor; the damping is $10^{-3}$ per turn, and the excitation is set so that $\varepsilon_y/\varepsilon_x$ = $10^{-3}$ when the ring is decoupled in x and y (no transverse coupling). Two skew quadrupoles of strength $10^{-2}$ $\mathrm{m}^{-1}$ stand for the residual coupling every ring has, and the discrepancy is an additional, unmodeled $10^{-3}$ $\mathrm{m}^{-1}$ on the same two elements, an amplitude we call $\kappa_{0}$, so q = 2. The parameters are six gradient errors of magnitude between 0.15\% and 0.4\%. The data are $\sigma_x^{2}$ and $\sigma_y^{2}$ at six monitors, twelve channels, each with a resolution of 1\% of its reading. Two skew-quadrupolar pickups, whose static response is proportional to the second moment $\langle xy\rangle $ of the equilibrium beam, are then added, one in each half of the ring, with a resolution of 1\% of $\sigma_x\sigma_y$ evaluated at the reference monitor. A third pickup, elsewhere in the ring, never enters a fit; it is the prediction target of Fig. 3(e), so that the strongest (third) grade of evidence is scored on a channel the fit has not seen.

With the size readings alone the loop closes falsely, and the numbers say how. The injected discrepancy and the gradient errors together move the six $\sigma_y^{2}$ readings by 18 to 20 standard deviations each: a signal of norm 47.7 in units of the channel noise, of which the six gradient errors reproduce all but a residual of norm 0.47. The statistic computed from noiseless data is 0.22, and the 95\% point of its null distribution is 12.6 from the $\chi^{2}$ law, or 12.7 in 2000 simulated realizations. Over 2000 realizations the test fires in 6.5\% of cases (Fig. 3(b)), close to its 5\% false-alarm rate, and the recovered coupling strength is 1.16 $\times$ $10^{-3}$ $\mathrm{m}^{-1}$ against a true 1.0 $\times$ $10^{-3}$, with a standard deviation of 2.7 $\times$ $10^{-3}$: the data cannot resolve the coupling at all. A converged loop, no alarm, and an error bar on the coupling nearly three times the coupling itself: the readings see the defect, and the model absorbs it.

The added pickups change the criterion; the residual is left as it was. With both of them, $\sigma_{\min}(PJ_\varphi)$ rises from 284 to 1390 (Fig. 3(a)), the standard deviation of $\hat{\varphi}$ falls from 2.7 $\times$ $10^{-3}$ to 5.1 $\times$ $10^{-4}$ $\mathrm{m}^{-1}$ (Fig. 3(c)), and the same test fires in 24.5\% of realizations. The 24.5\% is the power for the injected direction; the worst-direction bound of Sec. II G step 3 is lower, and S.6.1 compares the two. The rank of $PJ_\varphi$ is 2 in all three configurations, so the pickups improve the conditioning while the rank stays 2: in the units of step 3 of Sec. II G the smallest detectable strength falls from 1.6 $\times$ $10^{-2}$ to 3.4 $\times$ $10^{-3}$ $\mathrm{m}^{-1}$, a factor 4.7, while the injected strength is 1.0 $\times$ $10^{-3}$. That is the design statement of Sec. II D read as a design target.

The controls are the other half. With a purely parametric error and no discrepancy, $\hat{\varphi}/\sigma$ stays below 0.06 in all three configurations (Fig. 3(d)) and the firing rate stays at its nominal 5\%. The excluded pickup is then predicted to 1.41 $\pm$ 9.11, 1.01 $\pm$ 2.43 and 1.08 $\pm$ 1.39 noise units as the configuration improves (Fig. 3(e)), against a measured value of 1.16. The steady shrinkage of the predicted uncertainty, from $\pm9.11$ to $\pm1.39$ in noise units, is the primary evidence; a single realization sitting close to the measured value is subject to random scatter.

Three limitations exist. First, the size readings are not blind to a coupling error: through the modeled baseline coupling they respond at first order, with $\sigma_{\min}$ = 284; the failure is one of sensitivity. Second, for a ring nearly decoupled in x and y the size readings lose their first-order sensitivity to an injected coupling error because emittance coupling enters at second order, whereas 2xy pickups keep a first-order response fixed by their field pattern (Sec. V A). By contrast, an axis-aligned channel set loses the off-diagonal moment $m_{11}$ by parity for every beam, coupled or not, and cannot recover it regardless of resolution---the structural rank limit of Sec. V A. Third, the linearization has a range, measurable with the same Jacobians: at the amplitude used above, $\Delta\varphi$ = $\kappa_{0}$, the recovered strength is biased by 16\% and 13\% on the two skew quadrupoles, and the first-order prediction of the size response is off by 15\%, so a measurable part of the discrepancy response at that amplitude is second order. The test is therefore reported together with the amplitude at which it was computed, as in Sec. II F, and an alarm raised by size readings at the far end of the range constrains neither the size nor the sign of its cause.

In summary, the size of the parameter set a calibration can afford is fixed in advance by the redundancy $K-\mathrm{rank}(J_{\theta})$: six gradient parameters leave six residual degrees of freedom, one knob per quadrupole leaves two at ten parameters and none at twelve, at which point no statistic is left to evaluate. Model freedom, not channel resolution, is what lets a loop close falsely, so the numbers above are a lower bound on the difficulty. The pickup resolution is likewise an assumption: the non-centrality scales as $(\Delta\varphi\,\sigma_{\min}/\sigma_{\mathrm{pickup}})^{2}$, and every number in this subsection moves with it.

\textbf{Remark 3 (finite amplitude).} Corollary 2.1 is a statement about the linearized alternating fit. In a nonlinear loop the iteration is the linear one plus a term of the order of the residual curvature, so it contracts asymptotically at the same rate: the deviation from $\cos^{2}\theta_F$ is second order in the departure from the solution, and the trust region of (A5) is what bounds it. On the controlled model of this section, whose second moments are quadratic in the optics, the contraction measured at the injected amplitude agrees with $\cos^{2}\theta_F$ to 0.2\% (Supplemental Material, S.6.2), and the same run reports the cost that Corollary 2.1(ii) predicts: a tolerance $\varepsilon$ needs about $\log(1/\varepsilon)$ times the characteristic $1/\sin^{2}\theta_F$, which is 1300 cycles with the size readings alone and 170 with the two pickups.

The same algebra governs reconstruction with a prior (Corollary 2.2): the component of the error in $R(A^{\top})^{\perp}$ is fixed by the prior, a prior that does not cover it sets a floor that no iteration removes, and a controlled check is in Supplemental Material, S.4. A discussion of this test framework on a real lattice and in a beam experiment is given in Sec. VII.

\begin{figure*}[t]
\centering
\input{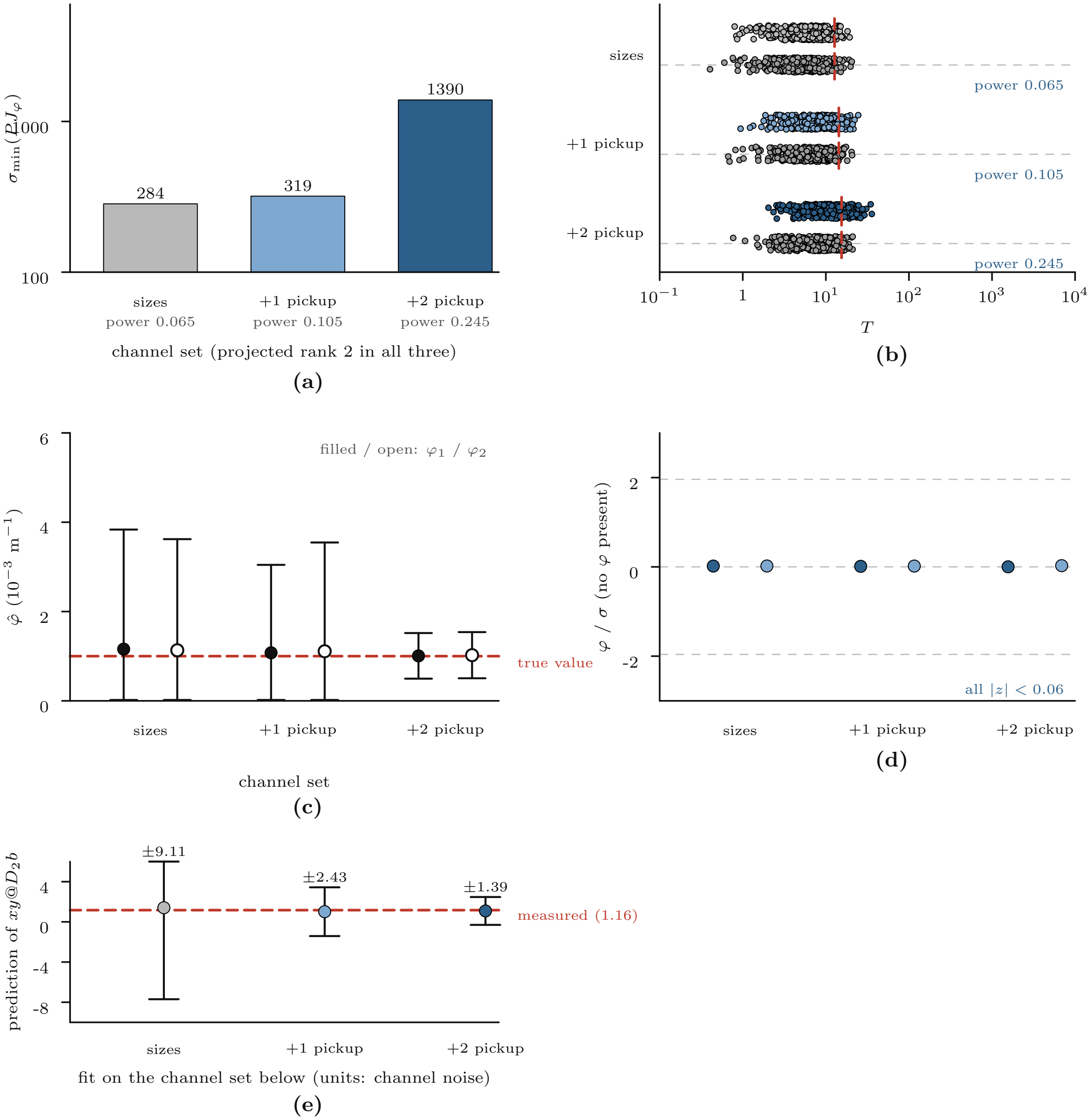}
\caption{Controlled linear model of Sec. VI D. (a) The smallest singular value of the projected discrepancy Jacobian $PJ_\varphi$ for the three channel configurations; the x--y-decoupled ring (where sizes-only first-order sensitivity to skew errors vanishes by parity symmetry) has rank 0 and is not drawn; the rank of $PJ_\varphi$ is 2 in the three coupled sets and 0 in the decoupled sizes-only limit, and the number under each bar is the firing rate of the residual test at the 5\% level (the decoupled limit has none). (b) The statistic T for 400 of the 2000 realizations of the channel noise, without (grey) and with (color) the injected discrepancy; the vertical line marks the 95\% point of the null distribution. (c) The recovered coupling strength with one standard deviation; filled and open symbols are the two skew quadrupoles and the horizontal line is the true value. (d) The same estimate when no discrepancy is present, in units of its own standard deviation. (e) The pickup at D2b, which never enters a fit, predicted from each configuration with one standard deviation including the parameter uncertainty; the horizontal line is the measured value. Vertical axes are in units of the channel noise except in (a) and (c).}
\label{fig:3}
\end{figure*}

\section{Discussion}

\subsection{A worked exercise on the real lattice}

To show the framework in use we take the lattice to be the STCF 2 GeV crab-waist design optics reported in Ref. \cite{r11} (885.232 m, single-interaction-point optics). The reference configuration fixes what is judged, not the physics: the demonstration below takes the channels to be the existing orbit monitors on the ring and the discrepancy to be the quadrupole gradient errors, which is the implementation of the transverse family for which numbers are given (Sec. V A). The monitors are designed at one per quadrupole (418), matching the discrepancy basis one to one. These numbers describe the diagnostic configuration (which channels, where they sit, and the basis in which the discrepancy is declared), not the quality of the lattice design. The optics are those of the solution of Sec. IV: $\beta_x$, $\beta_y$ and the betatron phase advances $\mu_x$, $\mu_y$ (together with the quadrupole lengths) at the 418 monitor locations are taken from that design, which is what makes the Jacobians below computable from a design table. The two sections work at different fidelities by design: Sec. IV goes from a parameter-level model to tracking, while the criterion needs only the linear optics and the declared basis.

A configuration that combines orbit monitors with synchrotron-light monitors enters the same recipe. Orbit monitors give rows of $A$ that carry the centroid response; light monitors give rows that carry the transverse sizes, and through them the second-moment block. Both families go into one $A$, and the criterion of Sec. II G then returns the same four quantities for the combined set: $\mathrm{rank}(PJ_\varphi)$, $\sigma_{\min}(PJ_\varphi)$, $\delta_{\min}$, and the number of attributable directions. The light monitors are not a second helping of the same information, since they populate moment directions that orbit monitors cannot reach (Sec. V A), so the combined rank can exceed either rank alone. Table II uses orbit monitors only; adding size monitors requires the beta-beating response of the optics, which is an extension of the same assembly. The comparison below fixes the error basis $\varphi$ to the 418 quadrupole gradient errors $b_{1}$ and the nuisance $\theta$ to the independent per-plane monitor gains (two per monitor), assuming known corrector calibrations and excluding monitor roll errors. It uses a corrector on every second quadrupole in each plane (209 per plane, a subset of the released set) so as to isolate the placement of the monitors.

Table II reports steps 3 and 4 of Sec. II G for three candidate monitor layouts, with $\theta$ the independent per-plane monitor gains.

A prediction made before the computation turns the demonstration into a test. The framework identifies the response per channel as the quantity that governs both objectives, and that response is largest where the beta function is extremal, which is at the quadrupoles. At full density (one monitor per quadrupole) the advantage of the quadrupole placement over the uniform-in-s layout is 2.3 at 209 correctors and 2.1 at 105, and it shrinks to 1.09 once every quadrupole carries its own corrector, where the denser corrector set breaks the local gain degeneracy of the uniform monitor layout; and the cost of layout choice is a below-density question. This geometric mechanism also explains why adjacent-quadrupole degeneracy and error leakage persist even in fast, high-statistics closed-orbit modulation measurements \cite{r6}: faster acquisition lowers the noise variance $\sigma^2$, whereas breaking the underlying collinearity requires improving the projected operator $PJ_\varphi$ through corrector density and monitor placement. The layout uniform in phase is kept as a negative control: it lowers $\sigma_{\min}$ by a factor of about seven (209 correctors), and its response matrix is numerically singular, because monitors equally spaced in phase span only a two-dimensional orbit space.

The design iterate is therefore this set of numbers, not layout intuition itself: any candidate layout, whether from experience or from an optimizer, reduces to the same $\sigma_{\min}$ and condition number and is compared on one table. These numbers were cross-checked by a second implementation of the same algebra; the condition number of the phase-uniform layout, and of its combination with the 418-corrector subset, is meaningful only as an order of magnitude $(10^{16}\text{--}10^{20})$, because its smallest singular value is set by floating-point noise.

\begin{table*}[t]
\centering
\footnotesize
\caption{The reference configuration of Sec. VII A, computed with the MAD-X optics table of the design lattice, with monitors at one per quadrupole (418). $\sigma_{\min}(PJ_\varphi)$ for the three monitor layouts against the three corrector subsets, and $\mathrm{cond}_{\max}$, the larger of the two single-plane orbit-response-matrix condition numbers for the 209 subset; the projected-operator condition numbers of Fig. 4 are deliberately separate. $\theta$ denotes the vector of independent per-plane monitor gains and $\sigma_{\min}$ is in m$^{-2}$ (Remark 2). Ratios A2/B: 2.3 (209), 2.1 (105) and 1.09 (418); A2/C: 7.2 (209). The C layout is a negative control; its condition number, and that of its combination with the 418-corrector subset, is set by floating-point noise and is meaningful only as an order of magnitude.}
\label{tab:II}
\begin{tabular}{lcccc}
\hline
Monitor layout & $\sigma_{\min}$, 209/plane & $\sigma_{\min}$, 105/plane & $\sigma_{\min}$, 418/plane & $\mathrm{cond}_{\max}$, 209/plane \\
\hline
on the quadrupoles (A2) & 9.36 & 6.26 & 14.01 & 7.6 $\times$ $10^{3}$ \\
uniform in s (B) & 4.06 & 2.95 & 12.79 & 3.9 $\times$ $10^{4}$ \\
uniform in phase (C, negative control) & 1.29 & 0.59 & 9.76 & 7.7 $\times$ $10^{16}$ \\
\hline
\end{tabular}
\end{table*}

\begin{table*}[t]
\centering
\caption{The reference configuration with the skew-quadrupole errors declared in the basis.}
\label{tab:III}
\begin{tabular}{lccc}
\hline
Declared basis & q & $\sigma_{\min}$ & rank at $10^{-8}$ \\
\hline
gradient errors $(b_{1})$ & 418 & 9.36 & 418/418 \\
skew errors $(a_{1})$ & 418 & 10.38 & 418/418 \\
gradients and skews & 836 & 9.36 & 836/836 \\
\hline
\end{tabular}
\end{table*}

Table III repeats the calculation on the same A2 layout, with 209 correctors per plane and the full $2\times2$ response matrix, and with the basis $\varphi$ taken as $b_{1}$, as $a_{1}$, and as the two together; the nuisance $\theta$ contains the independent per-plane monitor gains, and corrector calibrations and roll errors are not part of it.

Declaring the skew-quadrupole errors in the basis leaves the criterion intact on the real lattice: the 418 skew errors alone give $\sigma_{\min}$ = 10.38, and together with the 418 gradients they give 9.36, equal to the gradient-only value: on the uncoupled design optics the gradient errors act on the diagonal blocks of the $2\times2$ response matrix and the skew errors on the coupling blocks, the monitor-gain nuisances act only on the diagonal blocks, so $(PJ_{b_1})^{\top}(PJ_{a_1})$ = 0 and neither the rank nor the margin is lost. Which combination of corrector-monitor pairs responds to a skew error is fixed by the lattice phases, and that signature occupies the coupling block of the response matrix, separated from the diagonal block that carries the gradient errors; the split follows from the plane parity of the uncoupled linear response, the same principle as Proposition 1 applied to the plane label.

Two robustness checks belong with this table. Corrector calibration factors act only on the diagonal blocks and leave $\sigma_{\min}(a_{1})$ untouched; including the 418 monitor roll angles takes it down by 0.5\%, and adding the 418 corrector roll angles (209 per plane) brings the total to 0.8\%; in a 418-monitor, 209-corrector lattice the single-row (monitor) and single-column (corrector) mixtures are nearly orthogonal to the rank-one outer product that a skew error writes into the coupling block. The full spectra are shown in Fig. 4(a), together with the condition numbers of the projected operator $PJ_\varphi$: about $3\times10^{5}$ for the skew basis and $6\times10^{6}$ for the gradient and combined bases.

\begin{figure*}[t]
\centering
\input{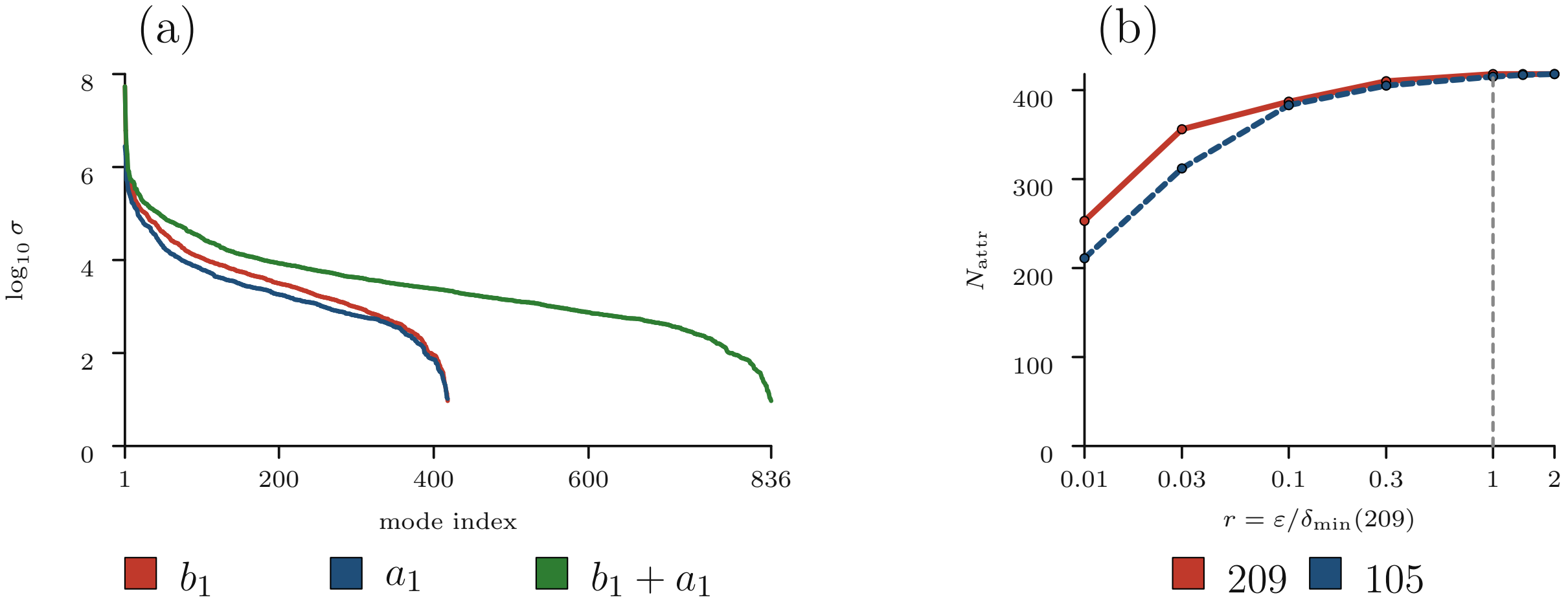}
\caption{Audit of the 885 m STCF lattice. (a) Singular-value spectra of the projected operator for the gradient basis (red), the skew basis (blue) and their sorted union (green; the diagonal and coupling blocks are disjoint); the three smallest values are 9.36, 10.38 and 9.36, the values of Table III, with condition numbers of about $3\times10^{5}$ for the skew basis and $6\times10^{6}$ for the gradient and combined bases. (b) Number of skew directions whose detectable amplitude is below r times the weakest direction of the 209-per-plane reference set, for that set (solid) and for a 105-per-plane halved set (dashed), both normalized to the reference set's weakest direction; the halved set keeps 415 of 418 directions at r = 1 and reaches 418 at r = 1.40, and the largest gap between the curves is 44 directions near r = 0.03.}
\label{fig:4}
\end{figure*}

The price of compromise is read directly off the table: cutting the per-plane correctors from 418 to 209 raises the detectable level $\delta_{\min}$ in the weakest direction by a factor 1.50 $(\sigma_{\min}$ from 14.01 to 9.36); cutting to 105 raises it by a further 1.49, a factor 2.24 in all; adopting the phase-uniform layout instead raises it by 7.2 (at 209 correctors). Fig. 4(b) prices the same trade in attributable directions rather than in the single weakest one: at a resolution three percent of the reference set's weakest direction the halved set loses 44 of the 418 directions, about a tenth of the set, compared with the 29\% drop in the weakest skew singular value. The cost in engineering space shows up in the visibility of the weakest direction, and the multiplier is in the table. The orbit instance is the most heavily instrumented case in which the framework can be checked against established practice, and nothing above is specific to the orbit. The framework is written on the channel set: a size reading, a coupling pickup and a monopole cavity enter it through the same three objects and differ only in the row they contribute.

The boundary of this computation is the boundary of the linear model of Sec. II E: a fixed channel set, a fixed parameter space and a declared resolution. A method whose operators differ needs the same computation with its own operators, and the claim of this paper stops where the operators stop being the ones written down in Sec. II.

\subsection{Discussion of the experimental test}

Sec. VI D completes the theoretical validation of the test on a controlled system in which every quantity is known exactly; on a real ring, a structural error of known magnitude can be injected for an injection-and-test experiment. The excitation of the linear coupling resonance by skew quadrupoles and the determination of the coupling coefficient with its phase from the known distribution of drives were established at the ISR and at LNLS \cite{r32,r33}, and the distinction between local and global coupling is used routinely in correction \cite{r34}. The practical question is whether an injected error is identifiable under a given model and channel set. If a machine run rejects a prediction about when the test fires, how large $\delta_{\min}$ is, or which errors it cannot see, what is ruled out is the input model on which the prediction was built (the optics table, the field-pattern list or the noise model, together with the instantiation of assumptions (A1)--(A5)), not the framework itself; the proofs of the propositions are given in Appendix A and the statistical properties of the test in Sec. VI. If the rejection disappears once the declared configuration is corrected, the error lies in the configuration (an input model that does not match the machine); if it reproduces across several locations, an assumption does not hold on the ring. A single rejection cannot separate the two within one run; distinguishing them is exactly what the two signs above provide.

\subsection{Where the coupling is a setpoint}

In a growing number of light sources the coupling is a setpoint: round-beam operation trades vertical emittance for intrabeam scattering and Touschek lifetime \cite{r2}, solenoids make local round beams \cite{r35}, and emittance exchange crosses the coupling resonance on purpose \cite{r36}. There the question is whether the coupling that was set is the coupling that is present, and quadrupole errors can mimic part of it; whether the source is a skew quadrupole, a solenoid or a damping wiggler \cite{r37}, the attribution question keeps the same form. That is why Sec. VI D can take the simplest coupling case as a representative, without needing the most topical one.

\subsection{Consequences for digital twins and phase-space reconstruction}

A digital twin is a model calibrated to a machine and used to predict states that the machine does not measure. Its usefulness rests on that calibration, which is now being automated \cite{r38} and performed as a Bayesian inversion of orbit-response data \cite{r7}. In the Booster instance of such an inversion, the inferred quadrupole correction factors cluster near unity to within a few percent yet correlate strongly with their neighbors, and part of the residual remains outside the quoted error bands \cite{r7}. Both signatures follow directly from near-inclusion (small $\theta_F$): the channel set resolves the mean correction while leaving neighboring patterns nearly collinear with the nuisance span, so the detectable level $\delta_{\min}$ bounds what can be separated, and a pre-campaign diagnostic audit both explains this correlation structure from the design optics and identifies which added channels break the degeneracy. The inverse problem being solved is the one this paper analyzes: the model parameters $\theta$ against the discrepancy $\varphi$ that the model does not contain. The counting bound of Proposition 2 therefore converts the questions of Sec. I into a sensor budget, before the calibration is attempted. Full attribution of q discrepancy parameters requires K $\ge$ $\mathrm{rank}(J_\theta)$ + q channels (a necessary counting bound, not a conclusion); the resolution requirement follows from $\sigma_{\min}(PJ_\varphi)$ against the noise budget, with $\sigma_{\min}$ defined relative to the declared column normalization of $J_\varphi$ (A4) and the declared noise model. The detectable level $\delta_{\min}$ is stated against the declared discrepancy basis, which may include longitudinal directions (Sec. V A), so the accounting supports the twin in the full dynamics: it fixes at what detectable level and in which directions discrepancies can be attributed, not where one channel type is counted in some number.

Phase-space reconstruction stands to the framework as a use to its precondition. Which moments a reconstruction can recover is the row space of A (Secs. II A and V A); whether the reconstruction is identifiable against a discrepancy basis is $\mathrm{rank}(PJ_\varphi)$ = q (Proposition 2); how fast the alternating reconstruction contracts is $\cos^{2}\theta_F$ (Corollary 2.1); and at what resolution is $\sigma_{\min}$ against the noise. A reconstruction on a channel set with $\mathrm{rank}(PJ_\varphi)$ $<$ q would converge, reproduce its data and be wrong in the same way as the loop of Sec. VI, which is why the criterion is worth computing before a reconstruction program is designed. It supplies the channel set on which the reconstruction program is well posed, not the program itself. By Corollary 2.2, this accounting provides a direct design companion to generative and differentiable-simulation reconstruction methods \cite{r23,r24}: choosing channels to enlarge $R(A^{\top})$ reduces the burden placed on the prior, whereas any component left in $R(A^{\top})^{\perp}$ inherits an irreducible error floor $\delta_M$ whenever the range $M$ of a chosen parameterization or prior excludes the true distribution, regardless of iteration budget. In the controlled two-dimensional synthetic test of Supplemental Material S.4.1 with a pre-trained variational auto-encoder, out-of-family truths remain pinned near $\delta_M$ (0.925 and 0.974) even when the null space shrinks to dimension one, where data alone reach 0.252 and 0.669. The same mechanism appears in maximum-entropy tomography using the Spallation Neutron Source measurement optics \cite{r25}: in simulated reconstructions from one-dimensional wire-scanner profiles, a Gaussian-prior posterior matches all measured projections identically yet fails to excavate an unmeasured hollow core, and Hoover notes that measurement optics are currently chosen by minimizing covariance-matrix uncertainty ``until a different criterion emerges''---the design-time gap that enlarging the rank and conditioning of $A$ addresses before data are taken.

Two consequences are worth stating plainly. An exact digital twin is not attainable: for any finite channel set $R(A^{\top})$ is a proper subspace, so the state outside it is supplied by the model and the prior, and no data check that part. The credibility that can be quoted is a pair of numbers --- the fraction of declared directions the configuration can attribute at a stated level, and the bound $\delta_M$ on the directions it cannot reach.

\subsection{Outlook}

Two extensions lie outside the scope of this paper.

The first is a six-dimensional tracking study. The criterion is linear in the deviation from an operating point (A5), and the boundary of that approximation is measured here only in the controlled example, where the first-order prediction of the size response is already off by 15\% at $\Delta\varphi$ = $\kappa_{0}$. A tracking study that carries crab-waist sextupoles, radiation damping and quantum excitation would give the degradation of $\sigma_{\min}(PJ_\varphi)$ with the error amplitude, and hence the radius of the trust region that A5 currently leaves to judgment.

The second is a wider channel set on the real lattice. The exercise of Sec. VII A now carries both a gradient and a skew-quadrupole basis, whereas a full coupled audit also involves solenoid errors and reads the second moments through synchrotron-light monitors and higher-order-mode cavities. Nothing in the construction restricts A to orbit monitors: adding those channels to the same A is a matter of assembly, and Sec. VII A already shows that a configuration combining orbit and light monitors enters the same recipe. The result would be a design study for the diagnostics of a coupled machine.
\section{Conclusion}

A coupled phase space can be designed at one end of a workflow and measured at the other, and the two are usually run as separate chains. The claim of this paper is that they are ends of one loop, and that three properties of that loop can be decided before either chain exists. Whether a channel set can see an effect is a question about the row space of its measurement operator; whether it can tell a wrong model from a miscalibrated instrument is a question about the component of the discrepancy that the parameters cannot reach; and how well a surviving error is determined, and how fast a fit separates the two, is one angle. None of the three needs a machine, a tracking campaign or a calibration record.

The test is proved on a controlled linear model and demonstrated in part on a real lattice; the beam-based experiment described in Sec. VII B is the natural next step.

In practice the framework moves diagnostic evaluation to the pre-construction phase: the configuration is questioned before it is installed, the design is solved jointly, and a converged fit carries a test of whether it converged on the machine or on an error. The accounting changes: channels are re-read as redundancy measured against the declared error basis, auditable before purchase and quantified when they are cut, and the trustworthiness of a calibration is assessed by a test with a nominal false-alarm rate that reports the detectable level alongside it. The same accounting fixes the sensor budget of a digital twin, establishes the precondition of a phase-space reconstruction, and bounds the irreducible error floor $\delta_M$ of any generative prior.

\section*{Data availability}

All parameters needed to reproduce the controlled example are given in Sec. VI and Appendix A, and the checks in the Supplemental Material are fully specified there. The audit configuration of Sec. VII A is distributed with the audit code as a machine-readable CSV file: it lists the quadrupole lengths and beta and phase at the 418 quadrupoles, the monitor positions declared in that section (one per quadrupole) and the corrector selection. The file encodes the configuration adopted for the calculation reported here, and a reader's own MAD-X Twiss table can be read in its place. The same package contains a lightweight Python implementation of the audit criterion, which reproduces Fig. 3, the A2 baseline row of Table II, the numbers of Table III and the matching parts of Fig. 4, and is archived at \url{https://github.com/IRIS-AccelBeams/storage-ring-diagnostic-audit} and \url{https://doi.org/10.5281/zenodo.24898568}.
\section*{Acknowledgments}
This work was supported by the National Key R\&D Program of China under Grant No. 2022YFA1602201 and by the National Natural Science Foundation of China under Grant Nos. 12675197, 12605275 and 12605250. We thank the Hefei Comprehensive National Science Center for their strong support on the STCF key technology research project.

\section*{AI Use Disclosure}
During the preparation of this work, the authors used DeepSeek-V4.1-Flash to assist in drafting and refactoring the Python audit scripts and in polishing the English of the manuscript. All mathematical derivations, physical modeling, and algorithmic design were directed by the authors. The authors reviewed all AI-assisted code and text, independently cross-checked the results, and take full responsibility for the content of the publication and the accompanying code package. We appreciate the Supercomputing Center of USTC for providing high-performance AI infrastructure services.
\appendix
\section{Local identifiability of a measurement set and the design of diagnostics}

\subsection{Setting, notation, and assumptions}

Let $\rho(x,y)$ be the beam distribution at a diagnostic location and

\begin{equation}
\begin{split}
m_{\alpha}&=\int x^{\alpha_1}y^{\alpha_2}\,\rho(x,y)\,dx\,dy,\\
&\qquad \alpha=(\alpha_1,\alpha_2)\in\mathbb{N}^2,\quad |\alpha|=\alpha_1+\alpha_2,
\end{split}
\tag{A1}
\end{equation}

its moments, with $m$ stacking all moments retained. At a dispersive location $x\to x+\eta\delta$, so a channel that resolves energy deviation responds to moments of the joint $(x,\delta)$ distribution; every statement below carries over under that substitution, which we record once. For longitudinal moments the index set automatically carries the $z$-direction: cavity-type channels (monopole and higher-order modes) act directly on the longitudinal coordinates, and none of the statements below depends on the cardinality of the index set, only on its being given. A pixelated imaging instrument (e.g., a streak camera) has, per pixel, a window-function weight, and its output is a linear combination of unnormalized moments such as $\int z^k\,\rho\,dz$; normalized moments are ratio quantities of that output and must be assigned separately.

We assume:

\begin{itemize}
\item \textbf{(A1) Linear response.} Channel $k$ returns $s_k=\int w_k\,\rho$, where $w_k=\sum_{|\alpha|\le n_k}c_{k\alpha}x^{\alpha}$ is a real polynomial of total degree $n_k$ whose coefficients are fixed by calibration.
\item \textbf{(A2) Additive noise.} $\varepsilon\sim\mathcal{N}(0,\sigma^2 I_K)$; bandwidth, integration time and signal-to-noise ratio enter only through $\sigma$ and $K$.
\item \textbf{(A3) Non-product feasibility set.} At least one variable shared by two dynamical processes appears in the feasibility constraints of both (used in Sec. IV; not required for Propositions 1-3 below).
\item \textbf{(A4) Finite-dimensional discrepancy.} The model discrepancy is $\delta=\delta(\phi)\in\mathbb{R}^K$ with $q$ parameters, and $J_\theta=\partial M/\partial\theta$, $J_\phi=\partial\delta/\partial\phi$ exist in a neighborhood of the operating point.
\item \textbf{(A5) Locality.} All statements are first order in deviations from that point. Where second-order terms are not small compared with first-order terms, sequential linearization inside a trust region replaces them.
\end{itemize}

\subsection{Lemma 1 (a channel measures one moment combination)}

\emph{If $w_k$ has total degree at most $n_k$, then $s_k=\sum_{|\alpha|\le n_k}c_{k\alpha}m_{\alpha}$. If in addition $w_k$ is homogeneous of degree $n_k$, the sum retains only $|\alpha|=n_k$.}

The window function of a pixelated imaging instrument is not a finite polynomial; its expansion in the moment basis needs infinitely many terms, so $s_k=\sum_\alpha c_{k\alpha}m_\alpha$ holds approximately on the retained moment subset, with the truncation recorded as a systematic error (Appendix A 3).

\emph{Proof.} Substituting $w_k=\sum_{|\alpha|\le n_k}c_{k\alpha}x^{\alpha}$ into (A1) and exchanging the finite sum with the integral gives the first claim. For homogeneous $w_k$ the coefficients of all terms with $|\alpha|\ne n_k$ vanish.

Stacking the $K$ channels gives

\begin{equation}
s=A\,m,\qquad A\in\mathbb{R}^{K\times N},\quad A_{k\alpha}=c_{k\alpha},
\tag{A2}
\end{equation}

with $A$ the \emph{measurement operator}: fixed by the field patterns and the calibration, independent of the beam.

\subsection{Proposition 1 (selection rule: rank by symmetry, variance by noise)}

The rank-by-symmetry half is the linear-algebraic form of the general statement that a symmetry of the model leaves the corresponding parameters unidentifiable; the sources are listed in S.2, and the symmetry at work here is the multipole content of the field pattern.

\textbf{(i)} The functionals of $m$ estimable without bias from $s$ are exactly $\{u^{\!\top}m:\ u\in\mathrm{row}(A)\}$; directions in the null space of $A$ are invisible in $s$.
\textbf{(ii)} Adding channels enlarges $\mathrm{row}(A)$ monotonically, whereas $\sigma$ enters only the covariance. Precision is governed by $\sigma$ and by the conditioning of $A$; which functionals are estimable depends on $A$ alone.
\textbf{(iii)} If every $w_k$ is homogeneous, rows of degree $n_k$ are supported only in the degree-$n_k$ block, so $A$ is block diagonal by degree.

\emph{Proof.} (i) Since $s=Am$, any $u=A^{\!\top}v$ gives $u^{\!\top}m=v^{\!\top}s$; conversely every unbiased linear functional of $s$ is of this form. (ii) $\mathrm{row}(A)$ depends on $A$ alone. For $u=A^{\!\top}v$ the estimator $v^{\!\top}s$ is unbiased with variance $\sigma^2\|v\|^2$; among all $v$ with $A^{\!\top}v=u$ the minimum is $v=A(A^{\!\top}A)^{+}u$, giving variance $\sigma^2u^{\!\top}(A^{\!\top}A)^{+}u$, the Gauss--Markov bound for that moment functional. Hence $\sigma$ sets variances and cannot change which functionals are estimable. (iii) follows from homogeneity as in Lemma 1.

\textbf{Moment resolution.} A single quadrupole-type channel with $w\propto x^2-y^2$ measures $m_{20}-m_{02}$ and nothing else; separating $m_{20}$, $m_{11}$ and $m_{02}$ requires three linearly independent degree-two weightings. It concerns which combinations are visible, not the measurement of all moments.

\textbf{Multipole truncation and cavity imperfections.} Assumption (A1) truncates the multipole expansion at degree $n_k$; leakage from higher multipoles is a systematic bias bounded by the next coefficient, not by $\sigma$. Real cavities have finite $Q$ and fabrication tolerances, so the off-block entries of $A$ are nonzero. Both must be bounded and reported (Appendix A 6).

\subsection{Proposition 2 (separability of parameter and structural error)}

Write the residual $r=y-M(\theta)-\delta(\phi)$ and linearize, $r\approx r_0-J_\theta\Delta\theta-J_\phi\Delta\phi$. Let $P_\theta$ be the orthogonal projector onto $\mathrm{R}(J_\theta)$ and $P=I-P_\theta$.

\textbf{Definition (separability).} With $J_\phi$ of full column rank $q$, the discrepancy is separable under a given measurement set iff $\mathrm{R}(J_\phi)\cap\mathrm{R}(J_\theta)=\{0\}$, equivalently $\mathrm{rank}(PJ_\phi)=q$.

\textbf{(i)} If $\mathrm{R}(J_\phi)\subseteq\mathrm{R}(J_\theta)$, there is $T$ with $J_\phi=J_\theta T$; then $\Delta\theta=-T\Delta\phi$ leaves $J_\theta\Delta\theta+J_\phi\Delta\phi=0$, so the residual is unchanged to first order while $\phi$ moves. The pair $(\theta,\phi)$ is not determined and $\hat\theta$ can sit away from the truth at no cost in residual, which is \emph{false closure}.
\textbf{(ii)} Under $H_0$ (no discrepancy), and evaluated at the least-squares estimate of $\theta$, $T=\|Pr\|^2/\sigma^2\sim\chi^2_{K-\mathrm{rank}(J_\theta)}$.
\textbf{(iii)} Components of the discrepancy inside $\mathrm{R}(J_\theta)$ are absorbed by $\theta$; only components in the complement reach the statistic.

\emph{Proof.} (i) by substitution. (ii) $Pr$ is the projection of Gaussian noise onto a subspace of dimension $K-\mathrm{rank}(J_\theta)$. (iii) by the definition of $P$.

\textbf{Parameter and structural error patterns.} Parameter errors are commonly described as global, low-order and channel-consistent, and structural errors as localized in the (mode $\times$ channel) plane. These are descriptive habits; the criterion itself is that $Pr$ is significantly nonzero. Making localization the definition would falsify the proposition, since a localized parameter error remains a parameter error.

\textbf{False closure at zero angle.} When $\sin\theta_F$ = 0 the condition of Proposition 2 fails, and Corollary 2.1(iii) gives the consequence: the fixed points of the alternating fit form an affine set, every point of which reproduces the same residual. Convergence and correctness separate there; this is the false closure of Sec. VI.

\subsection{Proposition 3 (one angle governs identifiability and convergence)}

Let $\theta_1\le\cdots\le\theta_q$ be the principal angles between $\mathrm{R}(J_\theta)$ and $\mathrm{R}(J_\phi)$, defined by $\cos\theta_i=\sigma_i(Q_\theta^{\!\top}Q_\phi)$ for orthonormal bases $Q_\theta$ of $\mathrm{R}(J_\theta)$ and $Q_\phi$ of $\mathrm{R}(J_\phi)$, and let $\theta_F=\theta_1$ be the Friedrichs angle, $\cos\theta_F=\sigma_{\max}(Q_\theta^{\!\top}Q_\phi)$. Whether the two subspaces intersect at all is decided by the smallest principal angle, so $\theta_F$ is the one that matters. Items (i) and (ii) are classical identities for pairs of subspaces; the sources are listed in S.2, and what is added here is their use as a criterion and as a design objective.

\textbf{(i)} Separability $\iff\theta_F>0$, and with $Q_\phi$ an orthonormal basis of $R(J_\phi)$, $\sigma_{\min}(PQ_\phi)=\sin\theta_F$; for orthonormal columns of $J_\phi$ this coincides with $\sigma_{\min}(PJ_\phi)$; for normalized but non-orthogonal columns it satisfies $\sigma_{\min}(J_\phi)\sin\theta_F\le\sigma_{\min}(PJ_\phi)\le\min(\sigma_{\min}(J_\phi),\sigma_{\max}(J_\phi)\sin\theta_F)$, and it falls below $\sin\theta_F$ whenever the declared basis is sufficiently ill-conditioned ($\sigma_{\min}(J_\phi)<\sin\theta_F$).
\textbf{(ii)} A block alternating least-squares cycle on the linearized problem contracts the error by $\cos^2\theta_F$ per cycle, the sharp rate for alternating projections between two subspaces \cite{r45}.
\textbf{(iii)} As $\theta_F\to\pi/2$, $\sin\theta_F\to1$ (fully separable) and $\cos^2\theta_F\to0$ (one cycle). As $\theta_F\to0$, $\sin\theta_F\to0$ and $\cos^2\theta_F\to1$ \emph{simultaneously}: unidentifiability and stalling are the same endpoint.

\emph{Proof.} (i) A nontrivial intersection is a common direction, i.e. a vanishing principal angle, i.e. $\theta_F=0$; and $\sigma_{\min}(PQ_\phi)^2=1-\sigma_{\max}^2(Q_\theta^{\!\top}Q_\phi)$ for orthonormal columns of $Q_\phi$. (ii) The linearized cycle is an alternating projection between the two subspaces, whose contraction factor is the squared cosine of the Friedrichs angle. (iii) by substitution.

\textbf{Corollary (diagnostic design).} With a declared physical normalization of the discrepancy parameters,

\begin{equation}
\max_{C}\ \sigma_{\min}\!\left(PJ_\phi(C)\right)\quad\text{s.t.}\quad \mathrm{cost}(C)\le B,
\tag{A3}
\end{equation}

i.e. maximize the worst-case separation. Report also the condition number $\sigma_{\max}(PJ_\phi)/\sigma_{\min}(PJ_\phi)$: rank says whether the discrepancy can be seen, conditioning says whether it can be used stably.

\subsubsection{Proof of Corollary 2.1}\label{app:proof-c21}

$M = I - G_\varphi^{-1/2} B G_\varphi^{1/2}$ with $G_\varphi = J_\varphi^{\mathsf{T}}J_\varphi$ and $B = (P J_\varphi G_\varphi^{-1/2})^{\mathsf{T}}(P J_\varphi G_\varphi^{-1/2}) \succeq 0$. Since B has eigenvalues $\sin^{2}\theta_i$, M is similar to I $-$ B, whose eigenvalues are $\cos^{2}\theta_i$; hence $\rho(M)$ = $\cos^{2}\theta_F$. The intersection of the ranges is trivial exactly when no unit vector in the span of $J_\varphi$ has its image in $\mathrm{range}(J_\theta)$, that is when $\sin\theta_F$ $>$ 0, which is $\mathrm{rank}(PJ_\varphi)$ = q. The third statement is the standard statement about alternating projections onto intersecting subspaces.

\subsubsection{Proof of Corollary 2.2}\label{app:proof-c22}

Write $\rho=\rho_M+\delta$ with $\rho_M$ the closest point of $M$ to $\rho$, so $\|\delta\|=\delta_M$. The data constrain only the component of $\rho$ in $R(A^{\top})$; the component in $R(A^{\top})^{\perp}$ is fixed by the prior. Hence, with $\sigma_{\min}(A)$ the smallest nonzero singular value of $A$, the data-constrained component obeys $\|P_{R(A^{\top})}(\hat\rho-\rho)\|\le\sigma/\sigma_{\min}(A)$, while any $\hat\rho\in M$ incurs total error $\|\hat\rho-\rho\|\ge\delta_M$ (and $\|P_{R(A^{\top})^{\perp}}(\hat\rho-\rho)\|=\|P_{R(A^{\top})^{\perp}}\delta\|\le\delta_M$ when $\hat\rho=\rho_M$). The condition $R(A^{\top}) + T_\rho M = V$ is the tangent-space form of the requirement that the prior constrain every direction the data leave free; the counting form follows by taking dimensions.

\subsection{Limits of validity}

\begin{enumerate}
\item \textbf{Linearization radius.} Report the deviation at which the second-order term reaches a stated fraction of the first-order term, and switch to sequential linearization beyond it.
\item \textbf{Finite-dimensional discrepancy.} Identifiability is relative to the declared basis $\phi$; the physical discrepancy is infinite-dimensional and $\delta(\phi)$ is a truncation of it.
\item \textbf{Operator truncation and crosstalk.} Bound the leakage of higher multipoles into $A$ and report the off-block magnitude (S.7.2), equivalently the conditioning of the block-diagonal approximation.
\end{enumerate}

\end{document}

%% file: figs/fig1_loop.tikz
\definecolor{c111111}{HTML}{111111}
\definecolor{c4a6fa5}{HTML}{4A6FA5}
\definecolor{c666666}{HTML}{666666}
\definecolor{cf3f6fa}{HTML}{F3F6FA}
\definecolor{cffffff}{HTML}{FFFFFF}
\begin{tikzpicture}[x=1mm,y=1mm,line cap=round,line join=round]
\draw[fill=cffffff,draw=c111111,line width=0.350mm,rounded corners=1.000mm] (3.000,38.000) rectangle (25.000,46.000);
\node[anchor=center,text=c111111,font=\fontsize{8.02pt}{8.99pt}\selectfont\bfseries] at (14.000,40.980) {$\mathcal{D}$};
\node[anchor=center,text=c666666,font=\fontsize{6.03pt}{6.76pt}\selectfont] at (14.000,34.000) {design optimizer};
\draw[draw=c111111,line width=0.250mm] (14.000,50.100) -- (14.000,48.200);
\draw[fill=c111111] (14.000,46.200) -- (13.150,48.200) -- (14.850,48.200) -- cycle;
\node[anchor=west,text=c666666,font=\fontsize{6.03pt}{6.76pt}\selectfont] at (16.200,48.000) {target};
\draw[fill=cffffff,draw=c111111,line width=0.350mm,rounded corners=1.000mm] (33.000,38.000) rectangle (55.000,46.000);
\node[anchor=center,text=c111111,font=\fontsize{8.02pt}{8.99pt}\selectfont\bfseries] at (44.000,40.980) {$\mathcal{S}$};
\node[anchor=center,text=c666666,font=\fontsize{6.03pt}{6.76pt}\selectfont] at (44.000,34.000) {simulator};
\draw[fill=cffffff,draw=c111111,line width=0.350mm,rounded corners=1.000mm] (63.000,38.000) rectangle (85.000,46.000);
\node[anchor=center,text=c111111,font=\fontsize{8.02pt}{8.99pt}\selectfont\bfseries] at (74.000,40.980) {$\mathcal{M}$};
\node[anchor=center,text=c666666,font=\fontsize{6.03pt}{6.76pt}\selectfont] at (74.000,34.000) {measurement system};
\draw[draw=c111111,line width=0.250mm] (25.000,42.000) -- (30.600,42.000);
\draw[fill=c111111] (33.000,42.000) -- (30.600,41.050) -- (30.600,42.950) -- cycle;
\draw[draw=c111111,line width=0.250mm] (55.000,42.000) -- (60.600,42.000);
\draw[fill=c111111] (63.000,42.000) -- (60.600,41.050) -- (60.600,42.950) -- cycle;
\node[anchor=center,text=c111111,font=\fontsize{6.03pt}{6.76pt}\selectfont] at (29.000,43.400) {$\theta$};
\node[anchor=center,text=c111111,font=\fontsize{6.03pt}{6.76pt}\selectfont] at (59.000,43.400) {$\hat{s}$};
\draw[draw=c111111,line width=0.250mm,dash pattern=on 1.40mm off 1.00mm] (14.000,28.000) -- (67.800,28.000);
\draw[fill=c111111] (70.000,28.000) -- (67.800,27.150) -- (67.800,28.850) -- cycle;
\draw[draw=c111111,line width=0.250mm,dash pattern=on 1.40mm off 1.00mm] (70.000,28.000) -- (16.200,28.000);
\draw[fill=c111111] (14.000,28.000) -- (16.200,28.850) -- (16.200,27.150) -- cycle;
\node[anchor=center,text=c111111,font=\fontsize{6.03pt}{6.76pt}\selectfont] at (41.000,24.100) {(i) output compatibility};
\node[anchor=center,text=c4a6fa5,font=\fontsize{5.83pt}{6.53pt}\selectfont] at (59.000,34.800) {(ii)};
\draw[draw=c111111,line width=0.250mm] (74.000,38.000) -- (74.000,20.600);
\draw[fill=cffffff,draw=c111111,line width=0.350mm] (74.000,18.800) circle (1.700);
\node[anchor=center,text=c111111,font=\fontsize{6.43pt}{7.20pt}\selectfont] at (74.000,17.900) {$-$};
\draw[fill=cffffff,draw=c111111,line width=0.350mm,rounded corners=1.000mm] (44.000,14.600) rectangle (66.000,22.600);
\node[anchor=center,text=c111111,font=\fontsize{6.03pt}{6.76pt}\selectfont] at (55.000,17.600) {residual};
\draw[draw=c111111,line width=0.250mm] (72.400,18.800) -- (68.600,18.800);
\draw[fill=c111111] (66.200,18.800) -- (68.600,19.750) -- (68.600,17.850) -- cycle;
\node[anchor=east,text=c4a6fa5,font=\fontsize{5.83pt}{6.53pt}\selectfont] at (42.400,15.400) {(iii)};
\draw[fill=cf3f6fa,draw=c111111,line width=0.350mm,rounded corners=1.000mm] (44.000,1.600) rectangle (66.000,9.000);
\node[anchor=center,text=c111111,font=\fontsize{6.03pt}{6.76pt}\selectfont] at (55.000,4.500) {$\chi^{2}$ test};
\draw[draw=c111111,line width=0.250mm] (55.000,14.600) -- (55.000,11.400);
\draw[fill=c111111] (55.000,9.000) -- (54.050,11.400) -- (55.950,11.400) -- cycle;
\draw[draw=c111111,line width=0.250mm] (44.000,18.800) -- (4.000,18.800);
\draw[draw=c111111,line width=0.250mm] (4.000,18.800) -- (4.000,35.600);
\draw[fill=c111111] (4.000,38.000) -- (4.950,35.600) -- (3.050,35.600) -- cycle;
\node[anchor=center,text=c666666,font=\fontsize{5.63pt}{6.31pt}\selectfont,rotate=90.0] at (1.900,28.000) {parameters};
\draw[draw=c111111,line width=0.250mm] (75.700,18.800) -- (80.000,18.800);
\draw[draw=c111111,line width=0.250mm] (80.000,18.800) -- (80.000,35.400);
\draw[draw=c111111,line width=0.250mm] (80.000,35.400) -- (80.000,35.600);
\draw[fill=c111111] (80.000,38.000) -- (80.950,35.600) -- (79.050,35.600) -- cycle;
\end{tikzpicture}

%% file: figs/fig2_twolevels.tikz
\definecolor{c111111}{HTML}{111111}
\definecolor{c1f3b5c}{HTML}{1F3B5C}
\definecolor{c4a6fa5}{HTML}{4A6FA5}
\definecolor{c666666}{HTML}{666666}
\definecolor{c9aa0a6}{HTML}{9AA0A6}
\definecolor{cbbbbbb}{HTML}{BBBBBB}
\begin{tikzpicture}[x=1mm,y=1mm,line cap=round,line join=round]
\draw[draw=cbbbbbb,line width=0.180mm,dash pattern=on 1.20mm off 1.20mm] (28.000,53.500) -- (28.000,10.500);
\draw[draw=cbbbbbb,line width=0.180mm,dash pattern=on 1.20mm off 1.20mm] (68.000,53.500) -- (68.000,10.500);
\draw[draw=c111111,line width=0.250mm] (16.000,12.000) -- (84.000,12.000);
\draw[draw=c111111,line width=0.250mm] (16.000,52.000) -- (16.000,12.000);
\draw[draw=c111111,line width=0.250mm] (14.800,12.000) -- (16.000,12.000);
\node[anchor=east,text=c111111,font=\fontsize{6.83pt}{7.65pt}\selectfont] at (14.000,11.100) {0};
\draw[draw=c111111,line width=0.250mm] (14.800,24.310) -- (16.000,24.310);
\node[anchor=east,text=c111111,font=\fontsize{6.83pt}{7.65pt}\selectfont] at (14.000,23.410) {200};
\draw[draw=c111111,line width=0.250mm] (14.800,36.620) -- (16.000,36.620);
\node[anchor=east,text=c111111,font=\fontsize{6.83pt}{7.65pt}\selectfont] at (14.000,35.720) {400};
\draw[draw=c111111,line width=0.250mm] (14.800,48.920) -- (16.000,48.920);
\node[anchor=east,text=c111111,font=\fontsize{6.83pt}{7.65pt}\selectfont] at (14.000,48.020) {600};
\draw[draw=c111111,line width=0.250mm] (15.280,18.150) -- (16.000,18.150);
\draw[draw=c111111,line width=0.250mm] (15.280,30.460) -- (16.000,30.460);
\draw[draw=c111111,line width=0.250mm] (15.280,42.770) -- (16.000,42.770);
\node[anchor=center,text=c111111,font=\fontsize{7.40pt}{8.29pt}\selectfont,rotate=90.0] at (5.000,32.000) {Touschek lifetime (s)};
\node[anchor=center,text=c111111,font=\fontsize{6.03pt}{6.76pt}\selectfont] at (28.000,4.000) {surrogate};
\node[anchor=center,text=c111111,font=\fontsize{6.03pt}{6.76pt}\selectfont] at (68.000,4.000) {tracking};
\draw[draw=c9aa0a6,line width=0.450mm] (28.000,23.080) -- (68.000,28.000);
\draw[fill=c9aa0a6] (28.000,23.080) circle (1.350);
\draw[fill=c9aa0a6] (66.650,26.650) rectangle (69.350,29.350);
\node[anchor=east,text=c111111,font=\fontsize{6.03pt}{6.76pt}\selectfont] at (25.400,22.230) {180};
\node[anchor=west,text=c111111,font=\fontsize{6.03pt}{6.76pt}\selectfont] at (70.600,27.150) {260};
\draw[draw=c4a6fa5,line width=0.450mm] (28.000,31.690) -- (68.000,45.230);
\draw[fill=c4a6fa5] (28.000,31.690) circle (1.350);
\draw[fill=c4a6fa5] (66.650,43.880) rectangle (69.350,46.580);
\node[anchor=east,text=c111111,font=\fontsize{6.03pt}{6.76pt}\selectfont] at (25.400,32.140) {320};
\node[anchor=west,text=c111111,font=\fontsize{6.03pt}{6.76pt}\selectfont] at (70.600,44.380) {540};
\draw[draw=c1f3b5c,line width=0.450mm] (28.000,31.080) -- (68.000,48.920);
\draw[fill=c1f3b5c] (28.000,31.080) circle (1.350);
\draw[fill=c1f3b5c] (66.650,47.570) rectangle (69.350,50.270);
\node[anchor=east,text=c111111,font=\fontsize{6.03pt}{6.76pt}\selectfont] at (25.400,28.230) {310};
\node[anchor=west,text=c111111,font=\fontsize{6.03pt}{6.76pt}\selectfont] at (70.600,48.070) {600};
\node[anchor=center,text=c666666,font=\fontsize{5.83pt}{6.53pt}\selectfont] at (48.900,6.800) {same three lattices, two levels};
\end{tikzpicture}